\documentclass[3p,times]{elsarticle}
\usepackage{graphbox}
\usepackage{float}
\usepackage{amssymb}
\usepackage[figuresright]{rotating}
\usepackage{amsthm}
\usepackage{makecell}
\usepackage[figuresright]{rotating}
\usepackage{amsmath}
\usepackage{multirow}
\usepackage{textcomp}
\usepackage{subcaption}
\usepackage{appendix}
\usepackage{lineno}
\usepackage{graphicx} 
\usepackage{enumitem}
\usepackage[colorlinks, linkcolor=blue, anchorcolor=blue,
            citecolor=blue]{hyperref}

\usepackage{algpseudocode}
\usepackage{geometry}
\usepackage{algorithmicx}
\usepackage[dvipsnames]{xcolor}
\usepackage[ruled,linesnumbered]{algorithm2e}
			
\usepackage{booktabs}
\usepackage{array, caption, threeparttable}

\usepackage[font=small,labelfont=bf,labelsep=none]{caption}

\biboptions{sort&compress}

\usepackage{cleveref}
\crefname{equation}{Eq.}{Eq.}
\crefname{table}{Table}{Table}
\crefname{figure}{Figure}{Figure}
\crefname{algorithm}{Algorithm}{Algorithm}

\begin{document}
\begin{frontmatter}
	\title{Efficient implicit implementation of high-order DG methods on hybrid CPU/GPU clusters}

	\author[label1,label2]{Jiaxin Wang}
	\author[label2]{Zhen-Guo Yan \corref{correspondinggauthor}}
	\ead{yanzhg@mail.ustc.edu.cn}
	\author[label1]{Kun Wang \corref{correspondinggauthor}}
	\ead{wangkun@buaa.edu.cn}
	\cortext[correspondinggauthor]{Corresponding author.}
	\author[label1]{Tiegang Liu}
	\author[label2]{Huajun Zhu}
	\address[label1]{LMIB and School of Mathematical Sciences, {Beihang University}, {{Beijing}, {P.R.China}}}
	\address[label2]{State Key Laboratory of Aerodynamics, Mianyang, Sichuan 621000, PR China}

	\begin{abstract}
		The GPGPU-based heterogeneous parallel implementation of implicit time discretization of the Navier-Stokes (NS) equations is studied on a 3D unstructured grid using direct discontinuous Galerkin methods.
		The primary aim of this paper is to explore efficient strategies for assembling the Jacobian matrix and optimal implementations of preconditioning methods on GPUs, which are the key difficulties for the efficient implementation of implicit methods on GPUs.
		Efficient strategies for assembling the Jacobian matrix on GPUs within the context of the modal discontinuous Galerkin method are studied. Jacobian-free methods are extended to the preconditioning, borrowing the idea from the Jacobian-free matrix-vector multiplication. Furthermore, simplification of the preconditioning matrix is proposed by discarding second-order and higher-order derivatives to reduce the computational cost.
		The impact of GMRES restart dimension and preconditioning effects is studied in GPU environments, with conclusions that obviously differ from those on CPUs. 
		Efficient preconditioning strategy and parameter choices are recommended by proposing an adaptive parameter choosing method. Comparisons of the explicit and implicit solvers are conducted on GPUs based on the optimized, efficient implicit solver. 
		The advantage of the implicit solver on GPUs is clearly demonstrated by the comparison results in steady state and stiff unsteady simulations.
		The tests also show that both high performance and good parallel scalability are achieved on hybrid CPU/GPU clusters.
	\end{abstract}


\end{frontmatter}

\section{Introduction}

Over the past decades, computational fluid dynamics (CFD) has been one of the most important applications of supercomputers.
The challenge in simulating multi-scale flows makes it necessary to combine advanced high-order numerical methods and up-to-date supercomputers.
Discontinuous Galerkin (DG) methods \cite{reedTriangularMeshMethods1973,cockburnRungeKuttaDiscontinuous1998} are promising for making full use of the computational power of modern supercomputers due to their flexibility in handling unstructured meshes and complex geometries, ease of h-p adaptation, compactness, and natural ease of parallelization.

The advantages of DG methods on GPUs have been extensively confirmed when combined with explicit time stepping.
Many researchers have studied the GPU and CPU/GPU hybrid parallelism for discontinuous Galerkin methods \cite{terranaGPUacceleratedLargeEddy2020,karakusGPUAcceleratedDiscontinuous2019,fabienManycoreParallelComputing2019,dongGPUAcceleratedDiscontinuousGalerkin2021,cuongnguyenLargeEddySimulationTransonic2022,chanGPUAcceleratedBernsteinBezierDiscontinuous2017,chanGPUacceleratedDiscontinuousGalerkin2016}.
Existing research has demonstrated that explicit DG methods possess inherent parallelism advantages on GPU architectures, with single-GPU roofline analyses consistently confirming their high computational efficiency.
Furthermore, due to the compact stencil nature of DG discretizations, asynchronous operations via CUDA streams enable near-optimal weak scaling efficiency approaching 100\% across multiple GPUs.

However, it is more difficult to achieve high computational efficiency for implicit time discretization on GPUs.
Existing studies indicate that it is much more difficult for
implicit schemes to make full use of the floating-point operation, both
in single-GPU performance and multi-GPUs parallel scalability \cite{terranaGPUacceleratedLargeEddy2020,fabienManycoreParallelComputing2019,cuongnguyenLargeEddySimulationTransonic2022}.

Implicit time stepping methods still possess their advantages when the
time step size is not constrained by temporal resolution requirements.
Firstly, implicit methods are always a more efficient and the most widely adopted choice in
steady state flow simulations \cite{yoon_lower-upper_1988}, which take up a large portion engineering simulations.
Secondly, implicit methods are demonstrated to be much more efficient
for stiff problems, in which the time step of explicit schemes is
usually by stability constraints instead of temporal accuracy
requirements \cite{yan_nektar_2021,pan_development_2022}. Note that those stiff problems are very common in CFD
simulations, such as those with low Mach number and high Reynolds number.
Thirdly, implicit methods are much more robust in dealing with flows with
complex geometries, in which it is very difficult to maintain high mesh
quality. One low-quality mesh will seriously decrease the time step size
of explicit schemes and make the simulation very expensive. Studies have
shown that implicit methods can achieve much higher time step sizes and
accelerate by orders of magnitude than explicit methods, even in very large 
parallel scale and modern accelerators, in such cases \cite{hillewaert_development_2013,yang_10m-core_2016}.

Compared to explicit methods, the primary performance bottlenecks for implicit schemes on GPU architectures lie in linear system solution and Jacobian matrix assembly operations.
Although the GMRES algorithm can eliminate the dependency on the full Jacobian matrix through matrix-free implementations \cite{luoFastMatrixfreeImplicit1998}, the preconditioning component requires the storage of the block-diagonal entries of the Jacobian matrix.
Existing research has demonstrated fully matrix-free preconditioning approaches \cite{cuongnguyenLargeEddySimulationTransonic2022}, or even complete omission of preconditioning \cite{jourdandearaujojorgefilhoMatrixfreeGMRESAlgorithm2021}, for unsteady flow simulations on GPUs.
Fabien et al. \cite{fabienManycoreParallelComputing2019} tested GPU matrix-free and matrix-based implementations using the roofline model, indicating that the matrix-free approach can achieve higher performance.
However, without efficient preconditioning methods, the advantages of matrix-free algorithms on GPUs may diminish.

The convergence efficiency of the GMRES solver is fundamentally governed by the choice of preconditioning strategy, its parallel implementation, and the configuration of critical algorithmic parameters.
Gauss-Seidel (GS) iterations exhibit strong data dependencies, making it challenging to achieve high parallel efficiency.
To address this issue, one approach is to employ level scheduling techniques \cite{saadIterativeMethodsSparse2003}.
Reordering the grid using a greedy coloring algorithm can reduce the number of groups, thus enhancing parallelism \cite{watkinsMultiGPUImplicitTime2016}.
However, this may compromise the effectiveness of preconditioning.
When extending to multi-GPU parallel environments, managing data dependencies becomes substantially more complex \cite{bocharovImplicitMethodSolution2020}.
Another approach to address this issue is by utilizing Jacobi iterations instead of Gaussian-Seidel iterations, as Jacobi iterations naturally lend themselves to parallelism \cite{wrightDataparallelLURelaxation1996, zehnerAccelerationDataparallelLowerupper2023}.
Existing literature \cite{zhouEfficientSamedimensionalImplicit2022} indicates that Jacobi iteration achieves superior performance compared to Gaussian-Seidel iteration on GPU architectures, with a comprehensive analysis of its iterative parameters.
When Jacobi and SGS iterations are employed as preconditioners in GMRES methods, the influencing factors become more complex.
Increasing the iteration count of preconditioning enhances its effectiveness, which simultaneously raises computational costs while reducing the number of GMRES iterations.
Excessive GMRES iterations significantly degrade computational efficiency, particularly on GPU platforms.
When solving steady-state flows using fully implicit methods, the rapid increase in time step size during residual convergence is accompanied by a substantial growth in GMRES iteration counts.
Consequently, the selection of preconditioning iteration numbers and restart dimensions directly determines computational efficiency.

This paper focuses on the GPU-oriented high performance optimization of an implicit modal direct discontinuous Galerkin (DDG) method \cite{liuDirectDiscontinuousGalerkin2009,chengDirectDiscontinuousGalerkin2016} to solve the Navier-Stokes equations.
Compared to the extensive studies of explicit in time solvers, implicit solvers are much more difficult and rarely studied in GPU-oriented high performance computing. The main contributions of this paper are:
\begin{itemize}
	\item Firstly, efficient strategies for assembling the Jacobian matrix on GPUs within the context of the modal discontinuous Galerkin method are studied, which is one of the main obstacles for the efficient implementation of implicit solvers on GPUs. Jacobian-free methods are extended to the preconditioning, borrowing the idea from the Jacobian-free matrix-vector multiplication. Furthermore, simplification of the preconditioning matrix is proposed to reduce the computational cost.
	\item Secondly, the impact of GMRES restart dimension and preconditioning effects is studied in GPU environments. Although extensively studied on CPUs, the results show that quite different conclusions should be drawn on GPUs. Efficient preconditioning strategy and parameter choices are recommended by proposing an adaptive parameter choosing method.
	\item Thirdly, comparisons of the explicit and implicit solvers are conducted on GPUs based on the optimized, efficient implicit solver. The roofline model and strong scalability test show that the implicit solver achieves both high performance and good parallel scalability. The advantage of the implicit solver on GPUs is clearly demonstrated by the comparison results in steady state and stiff unsteady simulations.
\end{itemize}

The structure of this paper is as follows: 
Section 2 presents the governing equations and numerical formulations.
Section 3 discusses the implementation details on a single GPU, including matrix-free algorithms, parallelization of preconditioning, and construction of the Jacobian matrix.
Section 4 provides implementation details of the algorithm under MPI-GPU hybrid parallelism.
Section 5 provides roofline model analysis of key computational kernels and strong scaling tests, accompanied by a detailed investigation of how GMRES and preconditioning parameters affect linear solver efficiency.
Section 6 presents accuracy verification of the GPU implementation for both steady and unsteady flows, provides a comprehensive comparison of computational efficiency between explicit and implicit time discretization schemes for steady and unsteady flow simulations, and includes performance benchmarking against other open-source implementations of implicit time discretization.
Section 7 gives a brief conclusion.

\section{Governing equations and numerical methods}

This section provides a concise introduction to the governing equations and numerical methodologies. 
Section 2.1 outlines the NS equations, while Section 2.2 presents the formulation for discretizing NS equations using the DDG method.

\subsection{Governing equations}
We focus on the compressible NS equations, which are nondimensionalized based on a reference length $L$, flow density $\rho_\infty$, and sound speed $a_\infty$.
The NS equations can be written in conservation form as
\begin{equation}
	\frac{\partial \mathbf{U}(x, t)}{\partial t}+\frac{\partial \mathbf{F}_k(\mathbf{U}(x, t))}{\partial x_k}=\frac{\mathbf{Ma}}{\mathbf{Re}}\frac{\partial \mathbf{G}_k(\mathbf{U}(x, t), \nabla \mathbf{U}(x, t))}{\partial x_k},
	\label{eq:NS}
\end{equation}
where the summation convention has been used, $\mathbf{x} = (x_1,x_2,x_3)$ represent three-dimensional coordinates, $\mathbf{Re}$ denotes the Reynolds number and $\mathbf{Ma}$ denotes the Mach number.
The conservative variable vector $\mathbf{U}$ is defined as
\begin{equation}
	\mathbf{U}=\left(\rho, \rho u, \rho v, \rho w, \rho e\right)^{\text{T}},
\end{equation}
inviscid flux vector $\mathbf{F}$ and viscous flux vector $\mathbf{G}$ are defined by
$$
	\mathbf{F}_j=\left(\begin{array}{c}
			\rho u_j                    \\
			\rho u_i u_j+p \delta_{i j} \\
			u_j(\rho e+p)
		\end{array}\right), \quad \mathbf{G}_j=\left(\begin{array}{c}
			0          \\
			\tau_{i j} \\
			u_i\tau_{i j}+q_j
		\end{array}\right),
$$
with
$$
	\begin{gathered}
		p=(\gamma-1) \left(\rho e-\rho u_k^2 / 2\right), \\
		q_j=\frac{1}{\gamma-1} \frac{\mu}{\operatorname{Pr}} \frac{\partial T}{\partial x_j}, \\
		\tau_{i j}=\mu\left[\frac{\partial u_i}{\partial x_j}+\frac{\partial u_j}{\partial x_i}-\frac{2}{3} \frac{\partial u_k}{\partial x_k} \delta_{i j}\right],
	\end{gathered}
$$
where $\rho , u , p$ , and $e$ denote the density, velocity, pressure, and specific total energy of the fluid, respectively.
$\operatorname{Pr}$ is the laminar Prandtl number taken as 0.72 for the ideal gas, $\mu$ represents the molecular viscosity, calculated by Sutherland’s law
$$
	\mu=T^{\frac{3}{2}} \frac{1+S/T_0}{T+S/T_0},
$$
where ${T_0}$ denotes the reference temperature, and $S$ is a constant which equals to 110 $K$.
$T$ is the temperature of the fluid, given by $T=\gamma \frac{p}{\rho}$.

\subsection{Spatial discretization}

We divide the computational domain ${\Omega}$ into a collection of non-overlapping mesh elements ${\Omega_e}$, multiply both sides of the \cref{eq:NS} by the test function $\phi$, and then perform integration by parts as follows
\begin{equation}
	\int_{\Omega_e} \frac{\partial \mathbf{U}}{\partial t} \phi d \Omega+\int_{\Gamma_e} \mathbf{F}_k \mathbf{n}_k \phi d \Gamma-\int_{\Omega_e} \mathbf{F}_k \frac{\partial \phi}{\partial x_k} d \Omega=\int_{\Gamma_e} \mathbf{G}_k \mathbf{n}_k\phi d \Gamma-\int_{\Omega_e} \mathbf{G}_k \frac{\partial \phi}{\partial x_k} d \Omega,
	\label{eq:DDGNS}
\end{equation}
where $\Gamma_e$ denotes the boundary of $\Omega_e$, and $\mathbf{n}_k$ denotes the unit outer normal vector to the boundary.
The test function space is selected as a broken Sobolev space
\begin{equation}
	V_h^{\overline{p}}=\left\{v \in\left[L_2(\Omega)\right]^m:\left.v\right|_{\Omega_e} \in\left[V_p^m\right] \forall \Omega_e \in \Omega\right\},
\end{equation}
which consisted of discontinuous vector-values polynomial functions.
$m$ denotes the dimension of the unknown vector and $\mathbf{V}_p^m\left(\Omega_e\right)$ is a space of polynomial functions in $\Omega_e$ with degree at most $\overline{p}$.
Then we find $\mathbf{U}_h \in \mathbf{V}_h^{\overline{p}}$ and $\phi_h \in V_h^{\overline{p}}$, the following form is obtained
\begin{equation}
	\begin{aligned}
		 & \frac{d}{d t} \int_{\Omega_e} \mathbf{U}_h \phi_h d \Omega+\int_{\Gamma_e} \mathbf{F}_k\left(\mathbf{U}_h\right) \mathbf{n}_k \phi_h d \Gamma-\int_{\Omega_e} \mathbf{F}_k\left(\mathbf{U}_h\right) \frac{\partial \phi_h}{\partial x_k} d \Omega=                                      \\
		 & \int_{\Gamma_e} \mathbf{G}_k\left(\mathbf{U}_h, \nabla \mathbf{U}_h\right) \mathbf{n}_k \phi_h d \Gamma-\int_{\Omega_e} \mathbf{G}_k\left(\mathbf{U}_h, \nabla \mathbf{U}_h\right) \frac{\partial \phi_h}{\partial x_k} d \Omega, \quad \forall \phi_h \in \mathbf{V}_h^{\overline{p}},
	\end{aligned}
	\label{eq:DDGNS2}
\end{equation}
where $\overline{p}$ denotes the dimension of the polynomial space, The numerical solution $U_h$ in the unit $\Omega_e$ is given by
\begin{equation}
	\mathbf{U}_h=\sum_{i=1}^N \mathbf{u}_i(t) \phi_i(x),
	\label{eq:caculate_eq}
\end{equation}
where $N$ denotes the number of basis functions and $\mathbf{u}$ denotes the solution coefficient vector.
In this work, the following Taylor basis functions which is introduced by Luo et al. \cite{luoReconstructedDiscontinuousGalerkin2010} are employed in the numerical simulations
\begin{equation}
	\begin{aligned}
		 & \phi_1=1, \phi_2=\frac{x-x_c}{\Delta x}, \phi_3=\frac{y-y_c}{\Delta y}, \phi_4=\frac{z-z_c}{\Delta z},                                                                                                                                                                                    \\
		 & \phi_5=\frac{\left(x-x_c\right)^2}{2 \Delta x^2}-\frac{1}{\left|\Omega_e\right|} \int_{\Omega_e} \frac{\left(x-x_c\right)^2}{2 \Delta x^2} d \Omega,                                                                                                                                                               \\
		 & \phi_6=\frac{\left(y-y_c\right)^2}{2 \Delta y^2}-\frac{1}{\left|\Omega_e\right|} \int_{\Omega_e} \frac{\left(y-y_c\right)^2}{2 \Delta y^2} d \Omega,                                                                                                                                                                \\
		 & \phi_7=\frac{\left(z-z_c\right)^2}{2 \Delta z^2}-\frac{1}{\left|\Omega_e\right|} \int_{\Omega_e} \frac{\left(z-z_c\right)^2}{2 \Delta z^2} d \Omega,                                           \\
		 & \phi_8=\frac{\left(x-x_c\right)\left(y-y_c\right)}{\Delta x \Delta y}-\frac{1}{\left|\Omega_e\right|} \int_{\Omega_e} \frac{\left(x-x_c\right)\left(y-y_c\right)}{\Delta x \Delta y} d \Omega,   \\
		 & \phi_9=\frac{\left(x-x_c\right)\left(z-z_c\right)}{\Delta x \Delta z}-\frac{1}{\left|\Omega_e\right|} \int_{\Omega_e} \frac{\left(x-z_c\right)\left(x-z_c\right)}{\Delta x \Delta z} d \Omega, \\
		 & \phi_{10}=\frac{\left(y-y_c\right)\left(z-z_c\right)}{\Delta y \Delta z}-\frac{1}{\left|\Omega_e\right|} \int_{\Omega_e} \frac{\left(y-z_c\right)\left(y-z_c\right)}{\Delta y \Delta z} d \Omega, \\
	\end{aligned}
\end{equation}
where  $\Delta x=0.5\left(x_{\max }-x_{\min }\right)$, $\Delta y=0.5\left(y_{\max }-y_{\min }\right)$, $\Delta z=0.5\left(z_{\max }-z_{\min }\right)$, and $\left(x_c, y_c, z_c\right)$ is the centroid of the element $\Omega_e$.
$x_{\min }$, $y_{\min }$, $z_{\min }$, $x_{\max }$, $y_{\max }$ and $z_{\max }$ are the maximum and minimum coordinates in the cell $\Omega_e$ in the $x$, $y$ and $z$ directions, respectively.
Based on the DG framework, one can write \cref{eq:DDGNS2} in the following semi-discrete form \cite{cockburnRungeKuttaDiscontinuous1998}.
\begin{equation}
	\begin{gathered}
		\int_{\Omega_e} \frac{\partial \mathbf{U}_h}{\partial t} \phi_i d \Omega= -\int_{\Gamma_e} \mathbf{F}^{inv}(\mathbf{U}_h^{+},\mathbf{U}_h^{-},\mathbf{n}_k) \phi_i d \Gamma+\int_{\Omega_e} \mathbf{F}_k\left(\mathbf{U}_h\right) \frac{\partial \phi_i}{\partial x_k} d \Omega\\
		+\int_{\Gamma_e} \mathbf{G}^{vis}(\mathbf{U}_h^{+},\mathbf{U}_h^{-},\nabla \mathbf{U}_h^{+},\nabla \mathbf{U}_h^{-},\mathbf{n}_k)\phi_i d \Gamma-\int_{\Omega_e} \mathbf{G}_k\left(\mathbf{U}_h, \nabla \mathbf{U}_h\right) \frac{\partial \phi_i}{\partial x_k} d \Omega,
	\end{gathered}
	\label{eq:rhs}
\end{equation}
where $\mathbf{U}_h^{+}$, and $\mathbf{U}_h^{-}$ denote the values of $U_h$ at interior and outer of $\Gamma_e$, and can be computed by \cref{eq:caculate_eq}.
The convective and viscous flux functions in \cref{eq:DDGNS2} are replaced by numerical flux functions $\mathbf{F}^{inv}$ and $\mathbf{G}^{vis}$.
For the convective flux, we adopt the Harten-Lax-van Leer-Contact (HLLC) flux \cite{toroRiemannSolversNumerical1997}.
The viscous flux of $\mathbf{G}^{vis}$ is discretized using the direct DG method \cite{liuDirectDiscontinuousGalerkin2009}, which can be expressed in the form of $\mathbf{G}_k\left(\overline{\mathbf{U}_h}, \nabla \widehat{\mathbf{U}_h}\right) \mathbf{n}_k$.
The common conserved quantities $\overline{\mathbf{U}}$ and their derivatives $\nabla \widehat{\mathbf{U}}$ on cell interfaces are calculated using
\begin{equation}
	\begin{aligned}                                                                                                                                                                                                                     \\
		 & \widehat{\mathbf{U}}_hx=\beta_0 \frac{[\mathbf{U}_h]}{\Delta} n_x+\overline{\partial_x \mathbf{U}_h}+\beta_1 \Delta\left(\left[\partial_{x x} \mathbf{U}_h\right] n_x+\left[\partial_{x y} \mathbf{U}_h\right] n_y+\left[\partial_{x z} \mathbf{U}_h\right] n_z\right), \\
		 & \widehat{\mathbf{U}}_hy=\beta_0 \frac{[\mathbf{U}_h]}{\Delta} n_y+\overline{\partial_y \mathbf{U}_h}+\beta_1 \Delta\left(\left[\partial_{y x} \mathbf{U}_h\right] n_x+\left[\partial_{y y} \mathbf{U}_h\right] n_y+\left[\partial_{y z} \mathbf{U}_h\right] n_z\right), \\
		 & \widehat{\mathbf{U}}_hz=\beta_0 \frac{[\mathbf{U}_h]}{\Delta} n_z+\overline{\partial_z \mathbf{U}_h}+\beta_1 \Delta\left(\left[\partial_{z x} \mathbf{U}_h\right] n_x+\left[\partial_{z y} \mathbf{U}_h\right] n_y+\left[\partial_{z z} \mathbf{U}_h\right] n_z\right),
	\end{aligned}
	\label{eq:DDG-flux}
\end{equation}
where $\Delta$ denotes the characteristic length of the corresponding face, $\beta_0 = 2$, $\beta_1 = 1/12$
are constant coefficients \cite{chengDirectDiscontinuousGalerkin2016}, and the jump operator and average operator are defined as
\begin{equation}
	[\mathbf{U}_h] = \mathbf{U}_h^{+} - \mathbf{U}_h^{-} ,\overline{\mathbf{U}}_h = \frac{1}{2}(\mathbf{U}_h^{+} + \mathbf{U}_h^{-}).
\end{equation}

Finally, \cref{eq:rhs} can be expressed in form of
\begin{equation}
	\mathbf{M} \frac{d \mathbf{u}}{d t}=\mathbf{R}(\mathbf{u}),
	\label{eq:time-equation}
\end{equation}
where $\mathbf{R}(\mathbf{u})$ denotes the residual vector.

\subsection{Time discretization}

This paper employs both implicit and explicit schemes to solve \cref{eq:time-equation}.
The implicit schemes adopted are the first-order backward differentiation method (BDF1, also referred to as the implicit backward Euler method) and the second-order backward differentiation method (BDF2). Meanwhile, an explicit third-order TVD Runge-Kutta method  (RK3) is also adopted for comparison\cite{cockburnRungeKuttaLocalProjection1990}.

The BDF1 and BDF2 can be expressed as
\begin{equation}
	\mathbf{N}\left(\mathbf{u}^{n+1}\right)=\frac{\mathbf{M}}{\Delta t} \Delta \mathbf{u}^{n+1}-\mathbf{R}(\mathbf{u^{n+1}})=0.
	\label{eq:Newton-noliner}
\end{equation}
and
\begin{equation}
	\mathbf{N}\left(\mathbf{u}^{n+1}\right) = \frac{\mathbf{M}}{\Delta t} (\frac{3}{2} \Delta \mathbf{u}^{n+1}  - \frac{1}{2}\Delta \mathbf{u}^{n})-\mathbf{R}(\mathbf{u}^{n+1}) = 0,
	\label{eq:BDF2}
\end{equation}
respectively.
The $n$ represents the quantity at the $n$ time step, $\Delta\mathbf{u}^{n+1} = \mathbf{u}^{n+1}-\mathbf{u}^n$.
We employ an inexact Newton's method \cite{demboInexactNewtonMethods1982} to solve the nonlinear system arising from the implicit time discretization.
With $\mathbf{u}^{k=0} = \mathbf{u}^{n} $, the $k$-th Newton iteration solves
\begin{equation}
	\mathbf{J}\left(\mathbf{u}^k\right) \Delta \mathbf{u}^k=\mathbf{J}\left(\mathbf{u}^k\right)\left(\mathbf{u}^{k+1}-\mathbf{u}^k\right)=-\mathbf{N}\left(\mathbf{u}^k\right),
	\label{eq:Newton}
\end{equation}
in which $\mathbf{J}\left(\mathbf{u}^k\right)=\partial \mathbf{N}\left(\mathbf{u}^k\right) / \partial \mathbf{u}^k$ is the Jacobian matrix of the residual vector $\mathbf{N}\left(\mathbf{u}^k\right)$.
The linear system \cref{eq:Newton} is solved inexactly using the GMRES \cite{luoFastMatrixfreeImplicit1998,saadIterativeMethodsSparse2003} until the residual meets the convergence criteria of
\begin{equation}
	\left\|\mathbf{N}\left(\mathbf{u}^{n}\right)+\mathbf{J}\left(\mathbf{u}^k\right) \Delta \mathbf{u}^{k+1}\right\| \leq \eta_n\left\|\mathbf{N}\left(\mathbf{u}^{k}\right)\right\| ,
\end{equation}
where $\eta_n = 0.01$ is used by default. Finally, $\mathbf{u}^{n+1}$ is set to $\mathbf{u}^{k+1}$.
For steady-state problems that do not require temporal accuracy at each time step, we set $K=1$ and the Newton iteration becomes
\begin{equation}
	\left(\frac{\mathbf{M}}{\Delta t}-\left(\frac{\partial \mathbf{R}}{\partial \mathbf{u}}\right)^n\right) \Delta \mathbf{u}^{n+1}=-\mathbf{R}\left(\mathbf{u}^n\right),
	\label{eq:im-equation}
\end{equation}
which is classical linear system noted as
\begin{equation}
	\mathbf{A} \mathbf{X}=-\mathbf{R}.
	\label{eq:ax-b}
\end{equation}

\section{Single GPU implementation}
This section primarily focuses on implicit time discretization implementations on a single GPU based on an efficient explicit solver on GPUs \cite{wangGPGPUbasedHeterogeneousParallel2025}.
The extra difficulties of the implicit solver mainly lie in the assembly of the Jacobian
matrix and the solution of the linear system of \cref{eq:Newton}, which will be the main
focus of this section. We will not restate the implementation of spatial discretization
operators on GPUs, which can be found in our previous paper \cite{wangGPGPUbasedHeterogeneousParallel2025}.

The first subsection provides the implementation strategy and assembly process for the Jacobian matrix on GPUs.
The second subsection will discuss the GPU implementation of the linear system solver, while the third subsection will briefly address matrix-free implementations.

\subsection{Approximating the Jacobian matrix vector operator}
In GMRES, the inner product of the Jacobian matrix with a vector ($\mathbf{A} \mathbf{X}$)
is frequently required. Two different methods are considered in this paper. The method to explicitly assemble the Jacobian matrix is presented in Sec.~\ref{sec:JacAssem}.
A Jacobian-free method is presented in Sec.~\ref{sec:JacFree}.

\subsubsection{Jacobian assembly for preconditioners}\label{sec:JacAssem}
The construction of the Jacobian matrix is crucial in this method, serving not only for the comparison between matrix-based and matrix-free approaches, but more importantly, for the efficient construction of the preconditioning matrix. 
The Jacobian matrix is stored in the Block Sparse Row (BSR) format. Similar to the residual calculation, the construction of the Jacobian matrix for each element and each face involves looping over Gauss integration points.
By examining \cref{eq:rhs}, the residual is obtained from the values of the conservation quantity at Gauss points, which are calculated using \cref{eq:caculate_eq}.
Within each element, the conservative variables and their derivatives with respect to the solution coefficient vector can be directly expressed as
\begin{equation}
	\frac{\partial \mathbf{U}_{h}}{\partial u_{j}}  = \phi_{j},\frac{\partial \mathbf{U}_{h}^{x}}{\partial u_{j}}  = \frac{\partial \phi_j}{\partial x} = \phi_{j}^{1},\frac{\partial \mathbf{U}_{h}^{y}}{\partial u_{j}}  = \frac{\partial \phi_j}{\partial y}= \phi_{j}^{2},\frac{\partial \mathbf{U}_{h}^{z}}{\partial u_{j}}  = \frac{\partial \phi_j}{\partial z}= \phi_{j}^{3},
	\label{eq:Ddof}
\end{equation}
in which a simpler notation $\phi_{j}^{k}, k =1, 2, 3$ is defined for clarity.
\cref{eq:DDG-flux} shows that the derivatives of the conservation quantity ($\widehat{\mathbf{U}}_x$) on the viscosity face flux are linear combinations of the left and right conservation quantities and their derivatives.
Similarly, their derivatives with respect to solution coefficient vector can be expressed as linear combinations of the test functions and their derivatives on the left and right elements.
The assembly formula for the Jacobian matrix ${\partial \mathbf{R}}/{\partial \mathbf{u}}$ in \cref{eq:im-equation} is as follows:
\begin{equation}
    \begin{aligned}
        \frac{\partial\mathbf{R}}{\partial u} = & \int_{\Omega_e} \frac{\partial\mathbf{F}_k(\mathbf{U}_h)}{\partial \mathbf{U}_h}\phi^{k}\frac{\partial \mathbf{U}_h}{\partial u} d \Omega - \int_{\Omega_e} \frac{\partial\mathbf{G}_k(\mathbf{U}_h, \nabla \mathbf{U}_h)}{\partial \mathbf{U}_h}\phi^{k}\frac{\partial \mathbf{U}_h}{\partial u}d \Omega \\
                                                & - \int_{\Omega_e}\frac{\partial\mathbf{G}_k(\mathbf{U}_h, \nabla \mathbf{U}_h)}{\partial \mathbf{\nabla U}_h}\phi^{k}\frac{\partial \mathbf{\nabla U}_h}{\partial u}d \Omega -\int_{\Gamma_e}\frac{\partial\mathbf{F}^{inv}(\mathbf{U}_h^{+},\mathbf{U}_h^{-})}{\partial \mathbf{U}_h^{{+/-}}}\phi\frac{\partial \mathbf{U}_h^{{+/-}}}{\partial u^{{+/-}}}d \Gamma \\
                                                & + \int_{\Gamma_e}\frac{\partial\mathbf{G}_k(\overline{\mathbf{U}_h}, \nabla \widehat{\mathbf{U}_h})}{\partial \overline{\mathbf{U}_h}}\mathbf{n}_k\phi\frac{\partial \overline{\mathbf{U}_h}}{\partial u^{{+/-}}} d \Gamma + \int_{\Gamma_e} \frac{\partial\mathbf{G}_k(\overline{\mathbf{U}_h}, \nabla \widehat{\mathbf{U}_h})}{\partial \nabla \widehat{\mathbf{U}_h}}\mathbf{n}_k\phi\frac{\partial \nabla \widehat{\mathbf{U}_h}}{\partial u^{{+/-}}}d \Gamma.
    \end{aligned}
    \label{eq:jacb-matrix-noint}
\end{equation}
To assemble the Jacobian matrix, four primary derivative matrices need to be computed, which are
\begin{equation}
	\frac{\partial\mathbf{F}_k(\mathbf{U})}{\partial \mathbf{U}},\frac{\partial\mathbf{G}_k(\mathbf{U}, \nabla \mathbf{U})}{\partial \mathbf{U}},\frac{\partial\mathbf{G}_k(\mathbf{U}, \nabla \mathbf{U})}{\partial \mathbf{\nabla U}},\frac{\partial\mathbf{F}^{inv}(\mathbf{U}^{+},\mathbf{U}^{-})}{\partial \mathbf{U}^{{+/-}}}.
	\label{eq:jacb-matrix-4}
\end{equation}
Finally, the derivative of the residual with respect to solution coefficient vector can be expressed as follows:
\begin{equation}
    \begin{aligned}
         & \frac{\partial\mathbf{R}^{e_1}_{m,j}}{\partial u_{n,i}^{e_2}} =\sum_{g=1}^{n_{c}}w_{g}^{c}\left\{(\frac{\partial\mathbf{F}_k^{e_1}(\mathbf{U}_h^{e_1})}{\partial \mathbf{U}_h^{e_1}}[i,m] - \frac{\partial\mathbf{G}_k^{e_1}(\mathbf{U}_h^{e_1}, \nabla \mathbf{U}_h^{e_1})}{\partial \mathbf{U}_h^{e_1}}[i,m])\phi_{j}^{k}\frac{\partial \mathbf{U}_h^{e_1}}{\partial u_{n}^{e_2}}\right\}_{g}                                                                                               \\
         & -\sum_{g=1}^{n_{c}}w_{g}^{c}\left\{\frac{\partial\mathbf{G}_k^{e_1}(\mathbf{U}_h^{e_1}, \nabla \mathbf{U}_h^{e_1})}{\partial \mathbf{\nabla U}_h^{e_1}}[i,m]\phi_{j}^{k}\frac{\partial \mathbf{\nabla U}_h^{e_1}}{\partial u_{n}^{e_2}}\right\}_{g}                                                                                                                                                                                                                                       \\
         & - \sum_{g=1}^{n_{f}}w_{g}^{f}\left\{\frac{\partial\mathbf{F}^{inv,e_1}(\mathbf{U}_h^{e_1},\mathbf{U}_h^{e_2})}{\partial \mathbf{U}_h^{e_1}}[i,m]\phi_{j}\frac{\partial \mathbf{U}_h^{e_1}}{\partial u_{n}^{e_1}} \right\}_{g}                                                                                                                                                                                                                                                             \\
         & + \sum_{g=1}^{n_{f}}w_{g}^{f}\left\{\frac{\partial\mathbf{G}_k^{e_1}(\overline{\mathbf{U}_h}, \nabla \widehat{\mathbf{U}_h})}{\partial \overline{\mathbf{U}_h}}[i,m]\mathbf{n}_k\phi_{j}\frac{\partial \overline{\mathbf{U}_h}}{\partial u_{n}^{e_1}}+ \frac{\partial\mathbf{G}_k^{e_1}(\overline{\mathbf{U}_h}, \nabla \widehat{\mathbf{U}_h})}{\partial \nabla \widehat{\mathbf{U}_h}}[i,m]\mathbf{n}_k\phi_{j}\frac{\partial \nabla \widehat{\mathbf{U}_h}}{\partial u_{n}^{e_1}}\right\}_{g}.
    \end{aligned}
    \label{eq:jacb-matrix}
\end{equation}
Here, $e_1$ and $e_2$ represent elements, $\mathbf{R}(\mathbf{U})^{e_1}_{m,j}$ represents the residual corresponding to the $j$-th degree of freedom of the $m$-th equation within element $e_1$,
$u_{n,i}^{e_2}$ represents the $i$-th degree of freedom of the $n$-th equation within element $e_2$,
$n_{c}$ and $n_{f}$ denote the numbers of Gaussian integration points for the element and the face, respectively, and $w_{g}^{c}$ and $w_{g}^{f}$ are their associated quadrature weights.
The subscript $g$ attached to the brace denotes that all enclosed variables are computed at the $g$-th Gauss point.

The derivative matrices in \cref{eq:jacb-matrix-4} are small ones with fixed size independent of the order. For example, ${\partial\mathbf{F}_k(\mathbf{U})}/{\partial \mathbf{U}}$ is  a $5\times 5$ matrix in the three-dimensional case.
In practical implementation, we construct the derivative matrix at each Gaussian point and assemble the Jacobian matrix blocks through multiple layers of loops.
\cref{Assemble-jcb} provides the code for constructing the Jacobian matrix of the convective term through volume integration, where the Jacobian matrix blocks are directly constructed using four nested loops.
Three main optimizations have been conducted to enhance the performance. Firstly, the derivative matrices, which need repeatedly read and write operations, are stored in the fast shared memory, which significantly accelerates the efficiency of assembling ${\partial\mathbf{R}(\mathbf{U})^{e_1}_{m,j}}/{\partial u_{n,i}^{e_2}}$.
Secondly, each matrix block is stored in column-major order, taking into account memory coalescing in matrix-vector multiplication on GPUs.
Thirdly, in this design we only need to calculate ${\partial \mathbf{U}_{b}^{e_1}}/{\partial \mathbf{U}^{e_1}}$ additionally When dealing with the Jacobian matrix for boundary conditions, in which $\mathbf{U}_{b}^{e_1}$ denotes the boundary conditions.
This is important because, when using free-stream conditions as the initial state, the contribution to the Jacobian matrix during the early stages of the flow primarily originates from boundary conditions—particularly the wall boundary conditions. 
Incorporating this contribution into the Jacobian matrix enhances the effectiveness of the preconditioner.

\begin{algorithm}[htp]
	\caption{Assemble Jacobian matrix (inviscid volume integration)}
	\label{Assemble-jcb}
	\tcc{$NFUNC$ denotes the number of basis functions, $n_{c}$ denotes the number of Gaussian points.}
	\tcc{shared memory}
	$shared \quad \frac{\partial\mathbf{F}_{1}}{\partial \mathbf{U}}[5\times 5], \frac{\partial\mathbf{F}_{2}}{\partial \mathbf{U}}[5\times 5], \frac{\partial\mathbf{F}_{3}}{\partial \mathbf{U}}[5\times 5];$\\
	$gloID          = blockIdx.x;$\\
	$locID          = threadIdx.x;$\\
	\tcc{$J$ denotes the local Jacobian matrix ($\frac{\partial\mathbf{R}(\mathbf{U})^{e_1}}{\partial u^{e_2}}$) caculate by each thread}
	$J = get\_local\_jacobian(gloID,locID);$\\
	\For{$gp = 0, \cdots, n_{c}$ }
	{
		caculate $\frac{\partial\mathbf{F}_{1}}{\partial \mathbf{U}},\frac{\partial\mathbf{F}_{2}}{\partial \mathbf{U}}$  and $\frac{\partial\mathbf{F}_{3}}{\partial \mathbf{U}};$\\
		$index = 0;$ \\
		\For{$m = 0, \cdots, 4$}
		{
			\For{$n = 0, \cdots, NFUNC-1$}
			{
				\For{$i = 0, \cdots, 4$}
				{
					\For{$j = 0, \cdots, NFUNC-1$}
					{
						$atomicAdd(J + index, \frac{\partial\mathbf{F}_{1}}{\partial \mathbf{U}}[m + i * NCV] * \phi_{j,x} * \phi_{n} + \frac{\partial\mathbf{F}_{2}}{\partial \mathbf{U}}[m + i * NCV] * \phi_{j,y} * \phi_{n}  + \frac{\partial\mathbf{F}_{3}}{\partial \mathbf{U}}[m + i * NCV] * \phi_{j,z} * \phi_{n} );$\\
						$index++$;\\
					}
				}
			}
		}
	}
\end{algorithm}

\subsubsection{Jacobian-free method}\label{sec:JacFree}
The Jacobian-free method defines the matrix-vector multiplication of the Jacobian matrix using a finite difference approximation of
\begin{equation}
	\frac{\partial \mathbf{R}}{\partial \mathbf{u}}(\mathbf{u}) \cdot \mathbf{q} \simeq \frac{\mathbf{R}(\mathbf{u}+\epsilon \mathbf{q})-\mathbf{R}(\mathbf{u})}{\epsilon}.
	\label{eq:MF-equation}
\end{equation}
The choice of $\epsilon$ is based on Reference \cite{parkPhysicsbasedPreconditioningNavier2009}.
In practice, $\mathbf{R}(\mathbf{u})$ is calculated and stored during the spatial discretization computation. Therefore, each matrix-vector multiplication requires updating $\mathbf{u}$ and performing one additional spatial discretization.
A significant advantage of the Jacobian-free approach lies in its elimination of the need for explicitly assembling the Jacobian matrix.

\subsection{GMRES with preconditioners}
The specific implementation of the GMRES algorithm with preconditioning is detailed in Reference \cite{saadIterativeMethodsSparse2003,yan_nektar_2021}, and we will not elaborate on them here.
Operations related to vectors in GMRES (such as vector operations related to the Hessenberg matrix and QR decomposition), which account for a relatively small portion of computational time, are implemented using the \textbf{cublas} library provided by NVIDIA.
In contrast, the Jacobian matrix related operations, representing the dominant computational cost, require specially designed kernel functions for optimal performance.
The inverse of the diagonal blocks of the sparse matrix is also computed using the \textbf{cublas} library.
The remaining part of this section will discuss the GPU parallel strategies for the preconditioner component.
This paper primarily considers two preconditioning methods: SGS($k$), and BRJ($k$), which will be introduced in the following.

\subsubsection{Symmetric Gauss-Seidel relaxation (SGS) preconditioner}
The SGS iteration formula is as follows:
\begin{equation}
	\begin{aligned}
		 & \hat{\mathbf{q}}^{0}=\mathbf{0},                                                                                   \\
		 & (\mathbf{D}+\mathbf{L}) \hat{\mathbf{q}}^{j-1 / 2}=\mathbf{R}-\mathbf{U} \hat{\mathbf{q}}^{j-1},                       \\
		 & (\mathbf{D}+\mathbf{U}) \hat{\mathbf{q}}^{j+1}=\mathbf{R}-\mathbf{L} \hat{\mathbf{q}}^{j-1 / 2}, j=1,2, \cdots, k, \\
	\end{aligned}
	\label{eq:SGS-PR}
\end{equation}
When $k = 1$, the SGS precondition is equivalent to the LUSGS precondition.
The challenge of parallelizing SGS preconditioning on GPUs lies in the necessity of performing a forward and backward Gauss-Seidel iteration.
This process exhibits strong data dependencies and can be optimized for more concurrency through level scheduling.
The ultimate concurrency heavily relies on the sorting of grid cells.
Using a greedy coloring reordering method to rearrange the grid can significantly enhance parallelism.
In three-dimensional cases, the grid can be divided into a maximum of 7 groups (6 neighbors).
In this paper, when using SGS preconditioning, grid reordering based on greedy coloring is applied to enhance parallelism.

\subsubsection{Block relaxed Jacobi iterative (BRJ) preconditioner}

Another preconditioning method with better parallelism is BRJ preconditioning \cite{sharovImplementationUnstructuredGrid2000}, which approximates the inverse of the matrix through Jacobi iterations.
In this method, there are no data dependencies during implementation, making it fully parallel.
Moreover, its matrix-free implementation is straightforward.
The computational complexity of a single iteration of this preconditioner in terms of floating-point operations is comparable to that of SGS.
However, the preconditioning effectiveness of a single iteration is inferior to that of SGS.
The iterative formula for BRJ preconditioning is as follows:
\begin{equation}
	\begin{aligned}
		 & \hat{\mathbf{q}}^0=\mathbf{0},                                                                                                                                       \\
		 & \hat{\mathbf{q}}^{j}=\omega \mathbf{D}^{-1}\left[\mathbf{q}-(\mathbf{L}+\mathbf{U}) \hat{\mathbf{q}}^{j-1}\right]+(1-\omega) \hat{\mathbf{q}}^{j-1}, j=1,2, \cdots, k,
	\end{aligned}
	\label{eq:BRJ-PR}
\end{equation}
where $\mathbf{q}$ is the vector to be preconditioned, $\hat{\mathbf{q}}^k = \mathbf{P}^{-1} \mathbf{q}$ is the vector after preconditioning and $\mathbf{L},\mathbf{U},\mathbf{D}$ denote the lower triangular, upper triangular and diagonal elements of the matrix $\mathbf{A}$, respectively.
Increasing the number of iterations $k$ can enhance the effectiveness of the preconditioning, but it will also increase the computational workload of the preconditioning process.
This article only considers $\omega = 1$.

\subsection{Matrix-free implementations}

In the GMRES algorithm, an important operation involving the Jacobian matrix is matrix-vector
multiplication , which makes the application of the Jacobian-free method
in \cref{eq:MF-equation} a natural choice.
However, a main challenge remains in developing a matrix-free preconditioning algorithm.
The preconditioning part necessitates the inversion of diagonal block matrices($\mathbf{D}^{-1}$) and the matrix-block vector multiplication involving off-diagonal blocks($(\mathbf{D}+\mathbf{L})\mathbf{q}$), making a matrix-free implementation comparatively more complex.
Although efforts have been devoted in eliminating the use of the inverse
of the diagonal matrix \cite{cuongnguyenLargeEddySimulationTransonic2022}, however, directly inverting the diagonal
matrix is still the most commonly adopted and one of the most efficient method.
Therefore, it is still explicitly assembled and stored because the preconditioning requires the inverse of the diagonal blocks.

Besides the operations related to the inverse of the digonal matrix, there are block matrix-vector multiplication in \cref{eq:SGS-PR} such as $\mathbf{U} \hat{\mathbf{q}}^j$. In theroy, they can also be obtained by \cref{eq:MF-equation}.
For example, if we need to compute the multiplication between a block matrix $\mathbf{L_{i,j}}$ of the sparse lower triangular matrix $\mathbf{L}$ and a vector $\mathbf{q_{i}}$, the computation can be performed using the following formula:
\begin{equation}
	\mathbf{L_{i,j}}\cdot \mathbf{q_{j}} = \frac{\partial \mathbf{R}(\mathbf{u_{e_i}},\mathbf{u_{e_j}})}{\partial \mathbf{u_{e_j}}} \cdot \mathbf{q_{j}} \simeq \frac{\mathbf{R}(\mathbf{u_{e_i}},\mathbf{u_{e_j}}+\epsilon \mathbf{q_{j}})-\mathbf{R}(\mathbf{u_{e_i}},\mathbf{u_{e_j}})}{\epsilon}.
	\label{eq:MF-face}
\end{equation}
The primary distinction between \cref{eq:MF-equation} and \cref{eq:MF-face} is that \cref{eq:MF-equation} requires only one residual evaluation to obtain the matrix-vector product of all elements, whereas \cref{eq:MF-face} entails multiple residual computations corresponding to different faces, where the face indices are determined by the sparsity pattern of the matrix.
However, for GPU computing, due to the mismatch between the storage format of sparse matrices and the order of face, the data structure initially designed for spatial discretization no longer meets the requirements for memory coalescing at this point.
Therefore, we have decided not to pursue a matrix-free implementation of SGS.

The implementation of the BRJ preconditioner is relatively more straightforward.
However, it should be noted that if \cref{eq:BRJ-PR} is directly used, we will encounter similar issues as those faced with the SGS preconditioning.
By rewriting \cref{eq:BRJ-PR}, we obtain the following form:
\begin{equation}
	\begin{aligned}
		 & \hat{\mathbf{q}}^0=\mathbf{0},                                                                                                                \\
		 & \hat{\mathbf{q}}^j=\omega \mathbf{D}^{-1}\left[\mathbf{q}-\mathbf{A} \hat{\mathbf{q}}^{j-1}\right]+ \hat{\mathbf{q}}^{j-1}, j=1,2, \cdots, k.
	\end{aligned}
	\label{eq:BRJ-MF}
\end{equation}
For matrix-free BRJ iterations using \cref{eq:BRJ-MF}, you can directly utilize \cref{eq:MF-equation}, which has already been implemented within the matrix-free component of the GMRES solver.
At this point, there is no need to fully assemble the Jacobian matrix; instead, only the diagonal block matrices need to be stored.

The matrix used for preconditioning is an approximation to the inverse of the matrix of the linear system; therefore, an exact formulation of the Jacobi of the residual is not required.
To enhance overall computational efficiency, only the P1 portion of the viscous flux is computed, while the second-order derivative components are disregarded.
In this scenario, the Jacobian matrix for P1 is precisely assembled.
When assembling the Jacobian matrix for P2 and higher, the viscous flux is calculated using the following formula:
\begin{equation}
	\begin{aligned}
		 & \widehat{\mathbf{U}}_x=\beta_0 \frac{[\mathbf{U}]}{\Delta} n_x+\overline{\partial_x \mathbf{U}}, \\
		 & \widehat{\mathbf{U}}_y=\beta_0 \frac{[\mathbf{U}]}{\Delta} n_y+\overline{\partial_y \mathbf{U}}, \\
		 & \widehat{\mathbf{U}}_z=\beta_0 \frac{[\mathbf{U}]}{\Delta} n_z+\overline{\partial_z \mathbf{U}}.
	\end{aligned}
	\label{eq:MF-DDG-flux}
\end{equation}
Another benefit of this simplification is that the Jacobi assembly kernel functions for P1, P2, and P3 can use the same kernel, eliminating the need for additional programming.

In the upcoming tests, SGS will employ the matrix-based form, while BRJ will utilize a matrix-free form.
Since the BRJ preconditioning only involves the diagonal blocks of the Jacobian matrix, in the upcoming implementation, if BRJ preconditioning is used, we will no longer assemble $L$ and $U$.
The assembly of the viscous-term Jacobian matrices for both preconditioners is based on the simplified formulation in \cref{eq:MF-DDG-flux}.

\section{Multi-GPU hybrid implementation}
The key of multi-GPU parallel algorithm design lies in communication optimization.
As have been illustrated, we use "ghost cells" to exchange the flow variables between different GPUs \cite{wangGPGPUbasedHeterogeneousParallel2025}.
Reference \cite{wangGPGPUbasedHeterogeneousParallel2025} has indicated that the DDG algorithm inherits the compactness of the DG algorithm, and spatial discretization achieves complete synchronization of computation and data transfer through two CUDA streams.
To accelerate inter-GPU data transfer, we employ NVLink technology.
The multi-GPU implementation of the matrix-free formulation \cref{eq:MF-equation} is conceptually straightforward, as the required communication patterns are already established within the residual computation phase.

The MPI parallelization of preconditioning becomes significantly complex because in a multi-GPU implementation of SGS, reproducing serial results entails identifying the inter-GPU dependency of ghost cells.
Although literature exists on implementing SGS preconditioning on structured \cite{menshovHighlyScalableImplementation2017} and unstructured \cite{bocharovImplicitMethodSolution2020} grids, the process remains complex.
In unstructured grids, the implementation approach still involves grouping MPI cells through coloring to ensure that there is no data contention between different groups.
The calculations proceed in the order of these groups, followed by MPI communication after each group completes its computations.

Considering the factors mentioned above, we are contemplating three approaches to implementing a hybrid CPU/GPU preconditioner:
\begin{enumerate}[label=\textbullet]
	\item Local SGS(LSGS($k$))\cite{sharovImplementationUnstructuredGrid2000}\\
	      We disregarding the jacobian matrices between different GPUs and applying SGS($k$) to the local Jacobian matrix of each individual GPU.
	      The iteration formula is as follows:
	      \begin{equation}
		      \begin{aligned}
			       & \hat{\mathbf{q}}^{0}=\mathbf{0},                                                                                              \\
			       & (\mathbf{D}_{in}+\mathbf{L}_{in}) \Delta \hat{\mathbf{q}}^{j-1 / 2}=\mathbf{R}-\mathbf{U}_{in} \Delta \hat{\mathbf{q}}^{j-1},     \\
			       & (\mathbf{D}_{in}+\mathbf{U}_{in}) \Delta \hat{\mathbf{q}}^{j}=\mathbf{R}-\mathbf{L}_{in} \Delta \hat{\mathbf{q}}^{j-1 / 2},  j=1,2, \cdots, k,\\
		      \end{aligned}
		      \label{eq:LSGS-PR}
	      \end{equation}
	      where the subscript $in$ represents the Jacobian matrix within the GPU.
	\item BRJ$(k)$\cite{sharovImplementationUnstructuredGrid2000}\\
	      Taking into account the efficient implementation of BRJ preconditioning on GPUs, we aim to enhance its performance by increasing the number of BRJ iterations $k$ in each preconditioning step.
	      An advantage of this approach lies in its ability to completely replicate serial results, irrespective of the sparse matrix structure, while delivering robust preconditioning effects.
	\item Hybrid local SGS + BRJ(HSGS($k$))\cite{sharovImplementationUnstructuredGrid2000}\\
	      To account for the influence of ghost cells in the SGS iteration, we employ Jacobi iteration for ghost cells and SGS iteration for cells within each GPU.
	      This approach is termed HSGS($k$), and the iteration formula is as follows:
	      \begin{equation}
		      \begin{aligned}
			       & \hat{\mathbf{q}}^{0}=\mathbf{0},                                                                                                                                          \\
			       & (\mathbf{D}_{in}+\mathbf{L}_{in}) \Delta \hat{\mathbf{q}}^{j-1 / 2}=\mathbf{R}-(\mathbf{U}_{in} + \mathbf{U}_{ghost} + \mathbf{L}_{ghost}) \Delta \hat{\mathbf{q}}^{j-1},     \\
			       & (\mathbf{D}_{in}+\mathbf{U}_{in}) \Delta \hat{\mathbf{q}}^{j}=\mathbf{R}-(\mathbf{L}_{in} + \mathbf{U}_{ghost} + \mathbf{L}_{ghost}) \Delta \hat{\mathbf{q}}^{j-1 / 2},  j=1,2, \cdots, k,\\
		      \end{aligned}
		      \label{eq:HSGS-PR}
	      \end{equation}
	      where the subscript $in$ represents the Jacobian matrix within the GPU, and $ghost$ represents the Jacobian matrix of the ghost cells.
	      This approach eliminates the data dependencies of the jacobian matrices between different GPUs, thus obviating the need for global synchronization in each preconditioning iteration.
	      The parallel strategy within each GPU block directly employs the parallel strategy of SGS.
\end{enumerate}

Similar to the single GPU implementation, SGS and HSGS preconditioners reorder local grids based on greedy coloring within each GPU.
The three aforementioned preconditioning methods do not require synchronization operations across multiple GPUs, as computations between different GPU cards involve no data dependencies.
Both LSGS and BRJ preconditioners do not require extra memory to store the Jacobian matrix between MPI units, thereby reducing the programming complexities.

\section{Performance analysis and Implementation details}
This section conducts systematic tests and analysis of the parallel strategies for implicit time discretization on GPUs, as presented in the previous two sections.
The GPU cards used in the present work are NVIDIA Tesla V100 GPUs containing 5120 CUDA cores.
In this section, the CPU comparison codes are presented in serial versions, utilizing the Intel(R) Xeon(R) CPU E5-2698 as the processing core.

Before conducting a performance analysis of the kernel functions, we first present the time consumption of each step in the CPU implementation, along with their corresponding GPU kernel functions.
Each iteration of \cref{eq:im-equation} includes three computational phases:
\begin{enumerate}[label=\textbullet]
	\item \textbf{RHS}: Residual computation, specifically referring to the evaluation of the right-hand side terms in \cref{eq:rhs}.
	\item \textbf{LHS}: The assembly of the linear system in \cref{eq:im-equation} primarily involves the assembly of the Jacobian matrix ${\partial \mathbf{R}}/{\partial \mathbf{u}}$.
	\item \textbf{LS}: The solution of the linear system in \cref{eq:im-equation} including the GMRES and preconditioning.
\end{enumerate}
The dominant computational cost in the \textbf{LS} phase stems from matrix-related operations, particularly matrix-vector multiplications ($\mathbf{A}\times \mathbf{X}$) and preconditioning.
\cref{tab:cpu-hotline} presents the CPU time consumption test results with second-order (P1) spatial discretization and the SGS($K=2$) preconditioner.
\begin{table}[htbp]
	\centering
	\caption{The time consumption for a single call of different operators on the CPU (P1). \textbf{LS} uses SGS($k=2$) preconditioning and matrix-based methods.}
	\label{tab:cpu-hotline}
	\begin{tabular}{llllll}
		\hline
		                          & \textbf{RHS}             & \textbf{LHS}             & \multicolumn{3}{c}{\textbf{LS} (30 iter)}                           \\
		\cline{4-6}
		\hline
		\multirow{2}{*}{time (s)} & \multirow{2}{*}{$0.243$} & \multirow{2}{*}{$3.725$} & SGS ($k=2$)                               & $A \times x$ & Total    \\
		\cline{4-6}
		                          &                          &                          & $1.95$                                    & $8.34$       & $11.929$ \\
		\hline
	\end{tabular}
\end{table}
As can be seen from the data in the table, preconditioning and matrix-vector multiplication operations account for more than 85\% of the entire \textbf{LS} computation.
The time proportion of the \textbf{RHS} is less than 2\%, so we will not discuss it further. Interested readers can refer to \cite{wangGPGPUbasedHeterogeneousParallel2025} for more details.

In the GPU implementation, we designed two major categories of kernel functions specifically for \textbf{LHS} and \textbf{LS}.
The kernels for \textbf{LHS} include $Kernel\_Jacb\_vol$, $Kernel\_Jacb\_face$, and $Kernel\_Jacb\_face\_MF$, primarily corresponding to the Jacobian matrix assembly formula in \cref{eq:jacb-matrix}.
The aforementioned three kernel functions are responsible for assembling the volume integral Jacobian matrix, the face integral Jacobian matrix, and the face integral Jacobian matrix with only diagonal blocks assembled, respectively.
During Jacobian matrix assembly, the SGS preconditioner utilize $Kernel\_Jacb\_face$, while the BRJ preconditioner employs $Kernel\_Jacb\_face\_MF$.
The kernel functions used in \textbf{LS} include $Kernel\_sweep$, $Kernel\_Dx$, $Kernel\_Ux$, and $Kernel\_Lx$.
$Kernel\_sweep$ denotes lower or upper sweep, the other three kernel functions represent $\mathbf{DX}$, $\mathbf{UX}$, and $\mathbf{LX}$ in \cref{eq:SGS-PR}.
Operations in the linear system solving part that are not related to sparse matrices are implemented using the \textbf{cuBLAS} library.
The inversion of the diagonal block matrix is performed using \textbf{cublasDgetrfBatched} and \textbf{cublasDgetriBatched}.

The remaining content of this section primarily focuses on the performance analysis of the aforementioned kernel functions and the parameter selection for the linear solver.
The single-GPU performance evaluations in this section are conducted using compressible Couette flow, while the multi-GPU scalability analysis is performed based on the ONERA M6 wing.
The setup is as follows.
\begin{itemize}
	\item The Couette flow.
The bottom plate with a fixed temperature ($T0$) is stationary, while the top one with a fixed temperature ($T1$) moves at a velocity of $U$.
The two plates are separated by a distance $H$.
Assume that the viscosity coefficient $\mu$ is a constant.
The analytic solution is given by 
\begin{equation}
	\begin{aligned}
		u & =\frac{y}{H} U, \quad v=0,                                                                                       \\
		p & =p_{\infty}, \quad \rho=\frac{p}{R T},                                                                           \\
		T & =T_0+\frac{y}{H}\left(T_1-T_0\right)+\frac{y}{H}\left(1.0-\frac{y}{H}\right) \frac{\operatorname{Pr} U^2}{2 c_p},
	\end{aligned}
\end{equation}
where $Pr$ is the Prandtl number and $c_p$ is the specific heat capacity at constant pressure.
we take $H$=2, $T_0$=0.8, $T_1$=0.85, The Mach number for the upper Wall $Ma$ = 0.1, and the Reynolds number $Re$ = 100 with a constant viscosity coefficient $\mu$.
	\item Transonic flows over the ONERA M6 wing.
	In this case, we consider a transonic flow over the ONERA M6 wing.
	The case takes a freestream Mach number of 0.84, an angle of attack of 3.06, and a Reynolds number of 10720000.
	The computational mesh with 582752 unstructured Tetrahedral elements and 108396 nodes.
	The strong residual-based artificial viscosity \cite{heImplementationMPIHybrid2022} is added to suppress the oscillations.
\end{itemize}

The Couette flow employs a computational mesh comprising 36,272 elements.
In this test case, the memory requirements for storing the Jacobian matrix are 0.52 GB, 3.25 GB, and 13.01 GB when using second-order, third-order, and fourth-order schemes.
The ONERA M6 wing employs 582752 unstructured tetrahedral elements and 108396 nodes.
In this test case, 8.57 GB, 53.55 GB, and 214.20 GB of memory are required to store the Jacobian matrix when using second-order, third-order, and fourth-order schemes.

Subsections 5.1, 5.2, and 5.3 will investigate the implementation strategies and parameter selection for GMRES and preconditioning on GPUs.
Kernel performance analysis and parallel scaling tests will be addressed in subsections 5.4 and 5.5.

\subsection{Sparse matrix-vector multiplication and Jacobian matrix assembly}

\cref{tab:Mv-gpu-time} provides the time consumption of schemes with different orders for matrix-based and matrix-free matrix-vector multiplication on a GPU.
\begin{table}[h]
	\centering
	\setlength{\abovecaptionskip}{0pt}
	\setlength{\belowcaptionskip}{10pt}
	\caption{Time consumption variation with order for matrix-based and matrix-free matrix-vector multiplication with and without a matrix on the GPU.}
	\label{tab:Mv-gpu-time}
	\begin{tabular}{llll}
		\hline
		        & P1        & P2        & P3       \\
		
		M*v     & $0.00093$ & $0.0046$  & $0.0175$ \\
		\hline
		M*v(MF) & $0.00092$ & $0.00461$ & $0.0188$ \\
		\hline
	\end{tabular}
\end{table}
In terms of computation time, the matrix-free and matrix-based methods are nearly equivalent.
It should be noted that the computational time of the matrix-free algorithm is related to the residual evaluation time.
The equations considered in our computations are the 3D Navier-Stokes equations.
When considering systems such as the 3D Euler equations or other simplified models, the computational time for matrix-based matrix-vector multiplication remains unchanged, whereas the execution time for matrix-free methods is reduced.
Consequently, in terms of computational efficiency, matrix-free approaches outperform matrix-based methods on GPU.
For subsequent computations, only matrix-free implementations will be employed for the matrix-vector multiplications within the GMRES algorithm.

The computational time requirements for different Jacobian matrix assembly methods on GPU and CPU platforms are shown in \cref{tab:total-acc}.
In CPU implementations, the Jacobian matrix is precisely assembled, and all operator implementations are matrix-based.
"P1 flux" indicates that the DDG flux calculation uses \cref{eq:MF-DDG-flux} and "Diag" indicates that only the block-diagonal entries of the Jacobian matrix are assembled.
\begin{table}[h]
	\centering
	\setlength{\abovecaptionskip}{0pt}
	\setlength{\belowcaptionskip}{10pt}
	\caption{Computational time requirements and acceleration for different Jacobian matrix assembly methods on GPU and CPU platforms.}
	\label{tab:total-acc}
	\begin{tabular}{lllllll}
		\hline
		\multicolumn{1}{l}{\multirow{2}{*}{ }} & \multicolumn{3}{l}{CPU time(s)} & \multicolumn{3}{l}{GPU time(s)}                                                                  \\
		\cline{2-7}
		                                       & \textbf{LHS}                    & \textbf{LHS} (P1 flux)          & acc    & \textbf{LHS} (P1 flux) & \textbf{LHS} (Diag) & acc    \\
		\hline
		P1                                     & $3.6s$                          & $3.6s$                          & $0\%$  & $0.028s$               & $0.0149$            & $47\%$ \\
		P2                                     & $40.8s$                         & $38.4s$                         & $6\%$  & $0.501s$               & $0.275s$            & $45\%$ \\
		P3                                     & $356.7s$                        & $232.7s$                        & $35\%$ & $4.183s$               & $2.561s$            & $40\%$ \\
		\hline
	\end{tabular}
\end{table}
The data in the table clearly shows that as the order increases, the benefits gained from simplifying the DDG flux become more significant.
In the CPU implementation, the total time for constructing the Jacobian matrix at P3 accuracy is reduced by 35\%.
In the subsequent tests, the higher-order terms of DDG will be ignored during Jacobian matrix assembly on the GPU, i.e., \cref{eq:MF-DDG-flux} will be used.
\subsection{GMRES iterations and restarts}
The GMRES algorithm requires a predefined number of GMRES iterations, $K$, which represents the dimension of the Krylov subspace.
When the number of GMRES iterations reaches $K$, if the computed result has not met the preset residual tolerance, the algorithm needs to restart.

\cref{tab:krylov-iter} provides the time consumption and residuals for GMRES with varying numbers of iterations and memory required for the GMRES.
The table compares the time taken on GPU and CPU, where $50*2$ denotes two iterations with a 50-dimensional subspace followed by a restart.
\begin{table}[h]
	\centering
	\setlength{\abovecaptionskip}{0pt}
	\setlength{\belowcaptionskip}{10pt}
	\caption{GMRES with varying numbers of iterations and restarts. The Jacobian matrix requires $3.25GB$ of memory ($0.67GB$ without $\mathbf{L}$ and $\mathbf{U}$).}
	\label{tab:krylov-iter}
	\begin{tabular}{lllllll}
		\hline
		            & 100                 & 50                  & 30                  & $50*2$              & $30*4$              \\
		\hline
		residual    & $1.5\times 10^{-4}$ & $1.6\times 10^{-3}$ & $4.2\times 10^{-3}$ & $1.7\times 10^{-4}$ & $7.2\times 10^{-5}$ \\
		CPU time(s) & $131.12$            & $64.63$             & $41.14$             & $121.31$            & $141.53$            \\
		GPU time(s) & $1.73$              & $0.77$              & $0.44$              & $1.51$              & $1.67$              \\
		Memory      & $2.13GB$            & $1.49GB$            & $1.22GB$            & $1.49GB$            & $1.22GB$            \\
		\hline
	\end{tabular}
\end{table}
With the same total number of iterations, employing more restarts can effectively reduce the computation time.
Comparing the results of 100 and 30*4 in the table, the latter achieves a lower residual in a shorter GPU time, whereas the CPU implementation takes longer for the latter.
This is because during the iterative solution process of GMRES, generating a Hessenberg matrix and converting it to an upper triangular matrix in each iteration involves inherently sequential operations that are difficult to parallelize, consequently imposing severe performance limitations on GPU architectures.
As the GMRES iteration progresses, the expanding dimension of the Hessenberg matrix imposes progressively severe performance penalties on both CPU and GPU architectures, with the impact being substantially more pronounced on GPU platforms.
On the other hand, the memory data in \cref{tab:krylov-iter} indicates that when the GMRES iterations reach 100, the memory required for GMRES iterations accounts for 65\% of the memory needed for the full Jacobian matrix.
If only the block-diagonal of the Jacobian is stored, the memory requirement for a GMRES iteration of 30 approaches approximately twice that of the stored Jacobian matrix.

The aforementioned results indicate that, in the GPU implementation, both too many and too few GMRES iterations can lead to slower convergence of GMRES.
For unsteady flows, the limited time step size alleviates system stiffness, typically enabling convergence within fewer than 30 GMRES iterations.
In contrast, for steady state flow simulations where time steps can theoretically be increased indefinitely, system stiffness intensifies dramatically, potentially requiring hundreds of GMRES iterations to achieve convergence.
With fixed GMRES convergence criterion, increasing the iteration count of the preconditioner can reduce the required number of GMRES iterations at the expense of higher preconditioning computational cost.
In the next subsection, we will provide a detailed discussion on the influence of preconditioning and GMRES parameter selection on convergence efficiency specifically for steady state flow simulations.

\subsection{Preconditioner test}
Research\cite{sharovImplementationUnstructuredGrid2000} has investigated the effects of different preconditioning methods and under distributed and shared memory settings on CPUs.
Due to the limited parallel granularity on CPUs, BRJ preconditioning is found to be significantly less effective compared to SGS and HSGS methods.
There is a fundamental distinction between GPU parallelism and CPU parallelism.
With much smaller parallel granularity on GPUs, the advantage of parallelism in preconditioning methods can be largely magnified.
Existing literature \cite{zhouEfficientSamedimensionalImplicit2022} indicates that Jacobi iteration achieves superior performance compared to Gaussian-Seidel iteration on GPU architectures, with a comprehensive analysis of its iterative parameters.
When Jacobi and SGS iterations are employed as preconditioners in GMRES methods, the influencing factors become more complex.

\subsubsection{Precondition effectiveness testing}
This section focuses solely on preconditioning performance testing on a single GPU card.
\cref{tab:pre-one} displays the time consumption for a single preconditioning step on the GPU.
\begin{table}[h]
	\centering
	\setlength{\abovecaptionskip}{0pt}
	\setlength{\belowcaptionskip}{10pt}
	\caption{GPU time consumption for a single preconditioning}
	\label{tab:pre-one}
	\begin{tabular}{lllllllll}
		\hline
		   & SGS ($k=1$) (LUSGS) & SGS ($k=2$) & BRJ($k=1$) & BRJ($k=2$) \\
		\hline
		P1 & $0.00161$           & $0.00381$   & $0.00021$  & $0.00139$  \\
		P2 & $0.00731$           & $0.01763$   & $0.00101$  & $0.00583$  \\
		P3 & $0.02624$           & $0.06314$   & $0.00370$  & $0.02280$  \\
		\hline
	\end{tabular}
\end{table}
We only provide GPU time with one and two preconditioning iterations.
To evaluate the optimal preconditioning strategy on the GPU, we test different preconditioning methods to determine the number of iterations and time required for GMRES to converge the residual to $5 \times 10^{-4}$.

\begin{figure}[htp]
	\begin{subfigure}[t]{0.45\linewidth}
		\centering
		\includegraphics[width=1\textwidth]{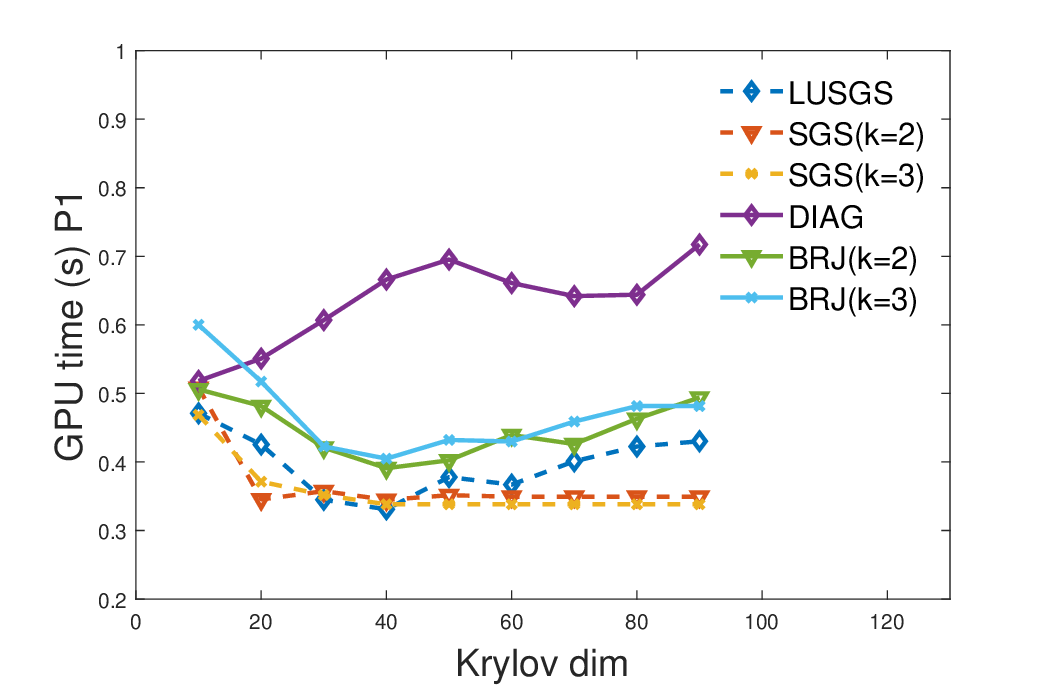}
		\caption{P1}
		\label{fig:pre-dim-t}
	\end{subfigure}
	\begin{subfigure}[t]{0.45\linewidth}
		\centering
		\includegraphics[width=1\textwidth]{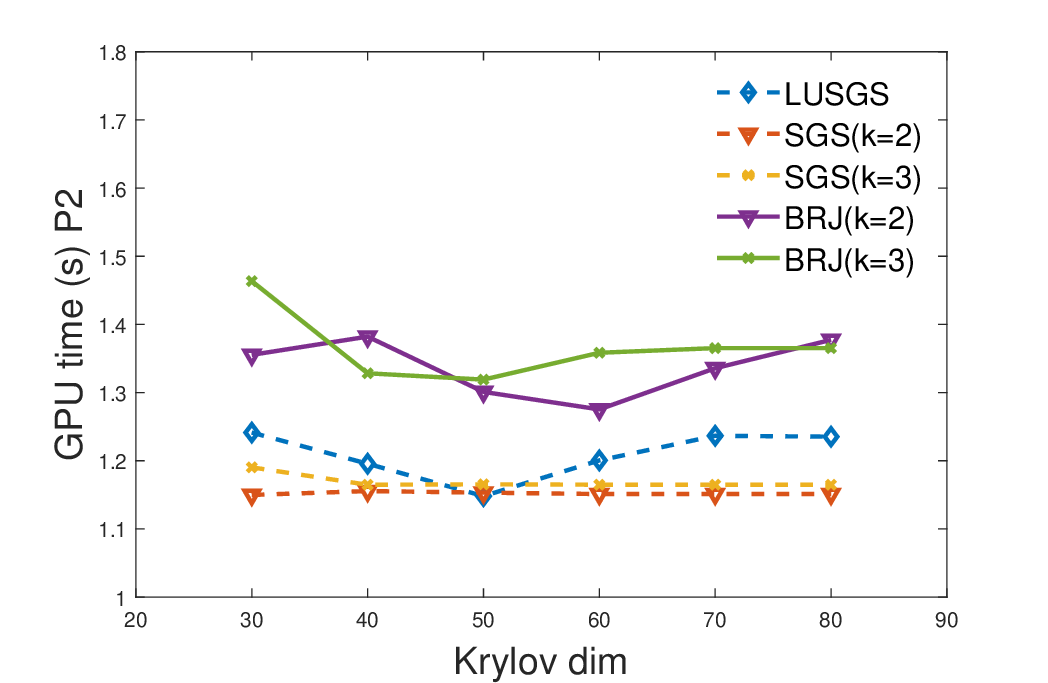}
		\caption{P2}
		\label{fig:pre-dim-t2}
	\end{subfigure}
	\begin{subfigure}[t]{0.45\linewidth}
		\centering
		\includegraphics[width=1\textwidth]{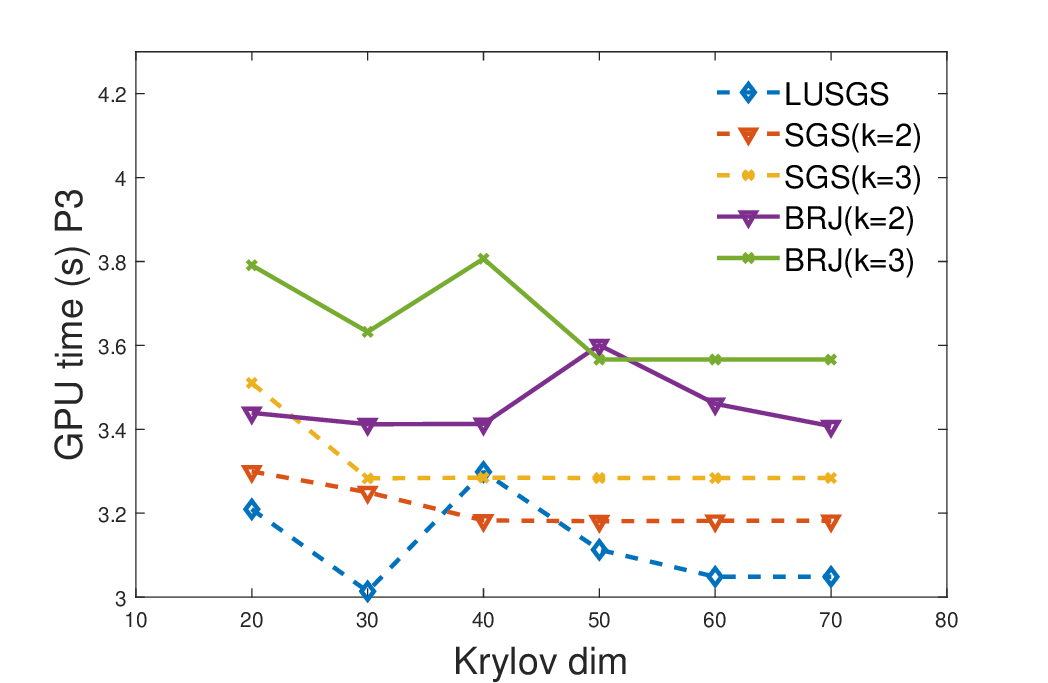}
		\caption{P3}
		\label{fig:pre-dim-t3}
	\end{subfigure}
	\caption{\quad Convergence times for SGS and BRJ preconditioning with varying parameters, the horizontal axis represents the dimension of the GMRES iterations (CFL = 1000).}
	\label{fig:pre-dim}
\end{figure}

Considering the impact of GMRES iteration counts on GPU performance, we first test the impact of varying GMRES iteration dimensions.
The iteration counts and convergence time for SGS and BRJ preconditioning with varying parameters are shown in \cref{fig:pre-dim}.
Based on the trend of GPU time with the change in GMRES iteration dimension as shown in the figure, the GMRES iteration dimension is set to 50 for the upcoming tests.
It is noted that the number of GMRES iteration ranging from 40 to 60 has relatively small impact on the overall iteration time.

\begin{figure}[htp]
	\begin{subfigure}[t]{0.45\linewidth}
		\centering
		\includegraphics[width=1\textwidth]{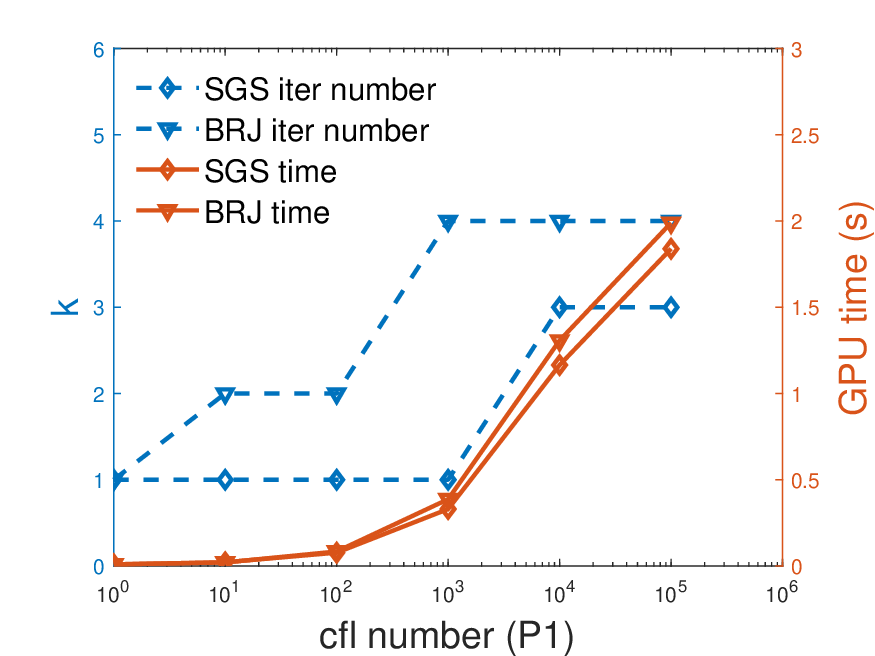}
		\caption{P1}
		\label{fig:pre-cfl-t}
	\end{subfigure}
	\begin{subfigure}[t]{0.45\linewidth}
		\centering
		\includegraphics[width=1\textwidth]{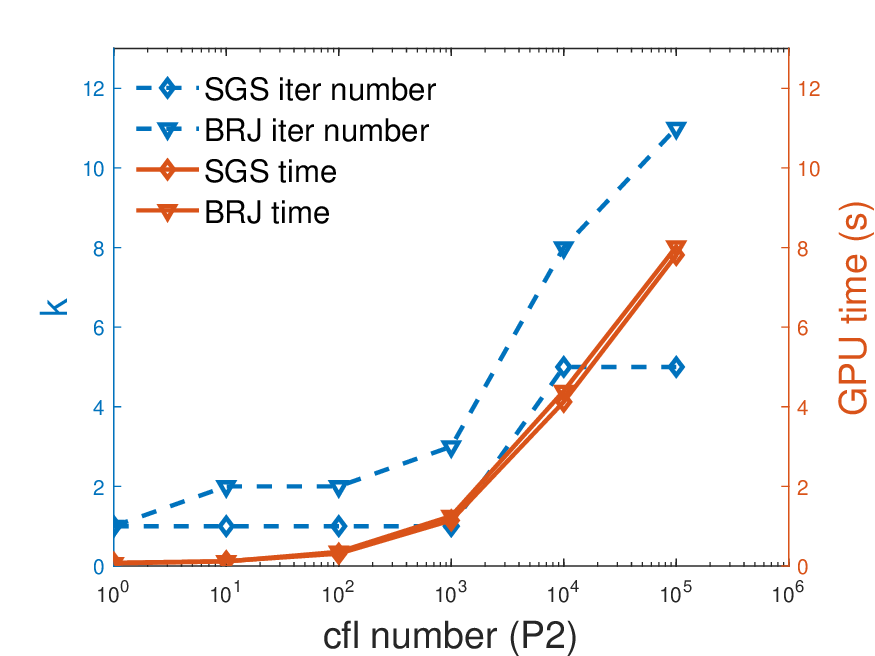}
		\caption{P2}
		\label{fig:pre-cfl-t2}
	\end{subfigure}
	\begin{subfigure}[t]{0.45\linewidth}
		\centering
		\includegraphics[width=1\textwidth]{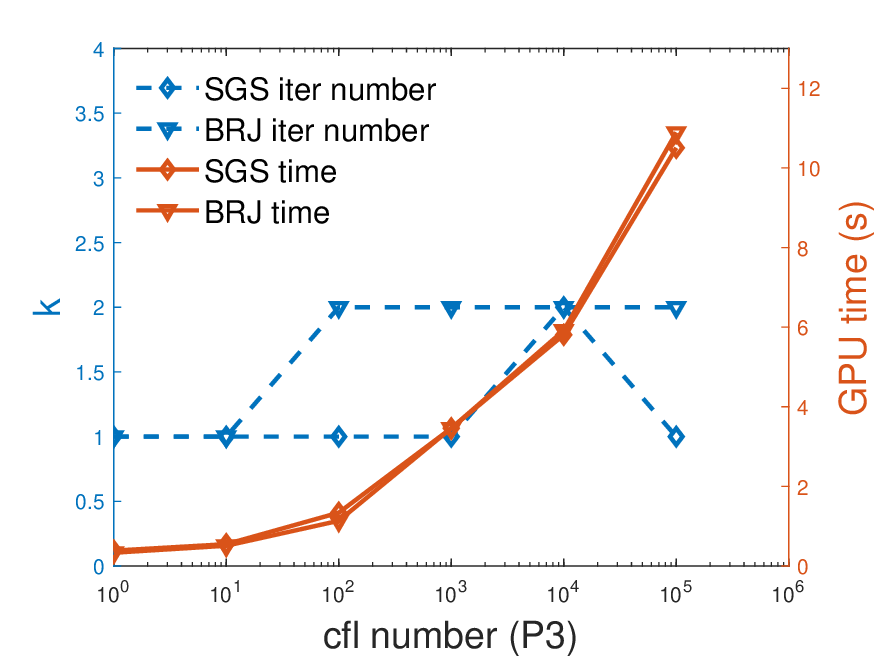}
		\caption{P3}
		\label{fig:pre-cfl-t3}
	\end{subfigure}
	\caption{\quad Convergence times for SGS and BRJ preconditioning with different CFL number, k represents the optimal value for the number of preconditioning iterations. (residual = $5\times 10^{-4}$)}
	\label{fig:pre-cfl}
\end{figure}

Another factor influencing the effectiveness of the preconditioning is the stiffness of the linear system.
We will test the performance of BRJ and SGS preconditioning with fixed the GMRES iteration dimension and convergence criteria but different stiffness by controlling the CFL number.
\cref{fig:pre-cfl} presents the results of the tests for P1-P3, where GPU time records the total time taken for the linear system solve.
The dashed curve represents the optimal preconditioning iteration $k$,
which is obtained by vary the preconditioning number and record the choice with the shortest time.

Increasing the CFL number leads to larger stiffness. Eventually, the
stiffness of the linear system equals the stiffness of the Jacobian
matrix when the CFL tends to infinity.
Although the results in the figure are case-specific, two key conclusions can be drawn from the results in the figure.
Firstly, BRJ preconditioning and LUSGS preconditioning are comparable in computational time on a single GPU.
This is especially notable when the CFL number is less than $10^3$, where the system stiffness is relatively low, resulting in essentially comparable convergence times for the linear systems solved with either preconditioner.
Secondly, as the system stiffness increases $k=1$ is no longer the optimal choice for SGS preconditioning.
The optimal number of iterations for SGS and BRJ preconditioning increases with the stiffness of the linear system.

\subsubsection{Adaptive parameter selection for preconditioners}
Based on previous tests, the optimal selection of parameters for the preconditioner should depend on the stiffness of the linear system.
However, in practical computations, the stiffness of the linear system is influenced by factors such as the flow field state, grid, and time step, making it challenging to obtain directly.
Given that the total number of iterations in GMRES can also reflect the current system's stiffness, we choose to predict the optimal preconditioner parameter selection for the next step by analyzing the number of GMRES restarts in the preceding flow field iterations.
Based on empirical evidence from test cases, we provide adaptive parameter selection strategies for SGS preconditioning in \cref{eq:SGS-adap},
\begin{equation}
	k_{1} = 1, \quad k_{i} =
	\begin{cases}
		k_{i - 1},     & r \leq k_{i - 1}, \\
		k_{i - 1} + 1, & r > k_{i - 1},
	\end{cases}
	\quad (i \geq 2)
	\label{eq:SGS-adap}
\end{equation}
and for BRJ preconditioning in \cref{eq:BRJ-adap}.
\begin{equation}
	k_{1} = 1, \quad k_{i} =
	\begin{cases}
		k_{i - 1},     & 2r \leq k_{i - 1}, \\
		k_{i - 1} + 1, & 2r > k_{i - 1}.
	\end{cases}
	\quad (i \geq 2)
	\label{eq:BRJ-adap}
\end{equation}
where $r$ denotes the number of restarts in the previous GMRES step,i denotes the flow field iteration step, $k_{BRJ}$ and $k_{SGS}$
represents the iterations number of BRJ and SGS preconditioning, respectively.
HSGS preconditioning on multi-GPUs employs the same parameter selection strategy as SGS preconditioning.

To evaluate the adaptive strategy, we tested two benchmark cases: the M6 wing, introduced earlier in this section, for high Reynolds number flows with shocks, and a flat-plate boundary layer at Mach 0.1 and 
Re = $5 \times 10^{6}$, featuring 13,056 quadrilateral cells with wall-normal clustering (grid stretching ratio $\approx$ 1:1000) to assess performance in low-Mach, highly stretched configurations.

All simulations were converged to a residual level of $10^{-6}$. 
Since the flows are steady, BDF1 was used, and the GMRES linear solver was configured to reduce the residual by two orders of magnitude. 
The CFL number was exponentially increased from 1 to 30,000 in 100 iterations for the M6 case, and from 1 to 100,000 over 400 iterations for the flat-plate case.
The results are summarized in \cref{tab:adaptive}.

\begin{table}[!htbp]
	\centering
	\setlength{\abovecaptionskip}{0pt}
	\setlength{\belowcaptionskip}{10pt}
	\caption{Results of adaptive parameter test, $*$ denotes failure to converge.}
	\label{tab:adaptive}
	\begin{tabular}{l|llllllll}
		\hline
		case&\multicolumn{8}{c}{GPU time(s) for the M6 wing under varying numbers of k.}\\
		\hline
		k           & 1 & 2   & 3   & 4 & 5  & 6 & 7 & adaptive\\
		brj    & $885.83$    & $765.63$    & $813.59$   & $749.37$  & $762.59$ & $723.24$ & $726.63$ &$693.08$  \\
		sgs    & $598.47$    & $530.68$    & $541.31$   & $571.35$  & $605.52$ & $640.82$ & $679.57$ &$522.71$  \\
		\hline
		case&\multicolumn{8}{c}{GPU time(s) for the flat-plate boundary layer under varying numbers of k}\\
		\hline
		k           & 7 & 9   & 11   & 13 & 15  & 17 & 19 & adaptive\\
		brj    & $*$    & $264.99$    & $236.98$   & $218.17$  & $201.31$ & $213.61$ & $220.34$ &$221.98$  \\
		k           & 4 & 5   & 6   & 7 & 8  & 9 & 10 & adaptive\\
		sgs    & $*$    & $*$    & $*$   & $222.32$  & $214.79$ & $200.13$ & $206.61$ &$219.10$  \\
		\hline
	\end{tabular}
\end{table}

The results in the table demonstrate that, for complex three-dimensional grids at high Reynolds numbers, the optimal iteration parameter varies significantly across different stages of the convergence process. 
In such cases, the adaptive strategy clearly outperforms any fixed parameter approach by dynamically adjusting to the evolving requirements of the solution.
For the flat-plate boundary layer case, using a fixed $k$ requires extensive manual experimentation to identify a value sufficient for convergence: 
values that are too low lead to divergence, while overly conservative choices incur unnecessary computational overhead. 
In contrast, the adaptive strategy achieves competitive performance comparable to fixed parameters, ensuring robust convergence without requiring any manual experimentation.
\subsection{Roofline model}
The roofline model \cite{williamsRooflineInsightfulVisual2009} allows us to identify the bottleneck of the current kernel functions.
The authors have provided the analysis of the roofline model for the \textbf{RHS} part in \cite{wangGPGPUbasedHeterogeneousParallel2025}, which confirms the high performance of the \textbf{RHS} part.
In this section, the emphasis is on investigating the performance of the kernel functions for the assembly of the Jacobian matrix and the linear system solving.

There are two kernel functions for assembling the Jacobian matrix related to face integrals: one is $Kernel\_Jacb\_face$, which assembles the complete Jacobian matrix, and the other is $Kernel\_Jacb\_face\_MF$, which only assembles the diagonal matrix.
For the assembly of the Jacobian matrix related to volume integrals, only the diagonal block matrix contributes, hence requiring only one kernel function, $Kernel\_Jacb\_vol$.
The kernel functions for solving the linear system include forward and backward sweeps ($Kernel\_sweep$), diagonal matrix-vector multiplication ($Kernel\_Dx$), upper triangular block vector multiplication ($Kernel\_Ux$), and lower triangular block vector multiplication ($Kernel\_Lx$).
Considering that the implementation of matrix-vector multiplication kernel functions is similar, we will only analyze the performance of $Kernel\_Dx$ and $Kernel\_Ux$.

\begin{figure}[htp]
	\begin{subfigure}[t]{0.49\linewidth}
		\centering
		\includegraphics[width=1\textwidth]{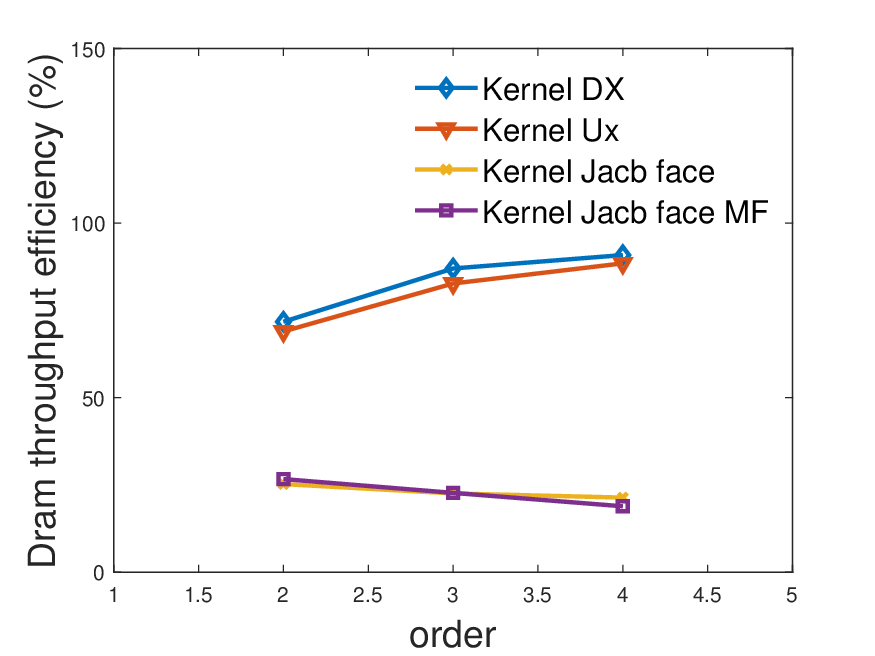}
		\caption{DRAM throughput efficiency}
		\label{fig:through}
	\end{subfigure}
	\begin{subfigure}[t]{0.49\linewidth}
		\centering
		\includegraphics[width=1\textwidth]{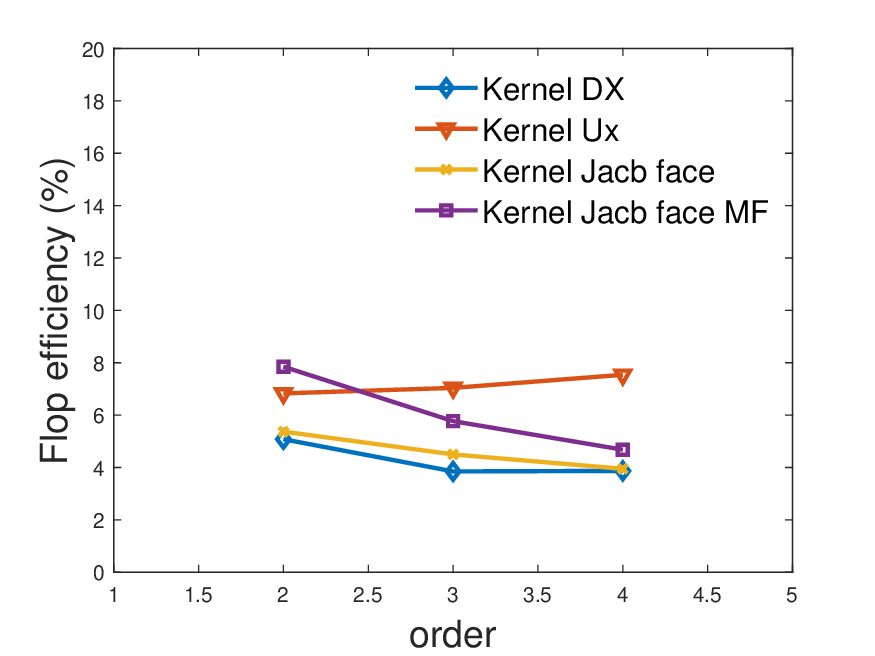}
		\caption{flop efficiency}
		\label{fig:flop}
	\end{subfigure}
	\begin{subfigure}[t]{0.49\linewidth}
		\centering
		\includegraphics[width=1\textwidth]{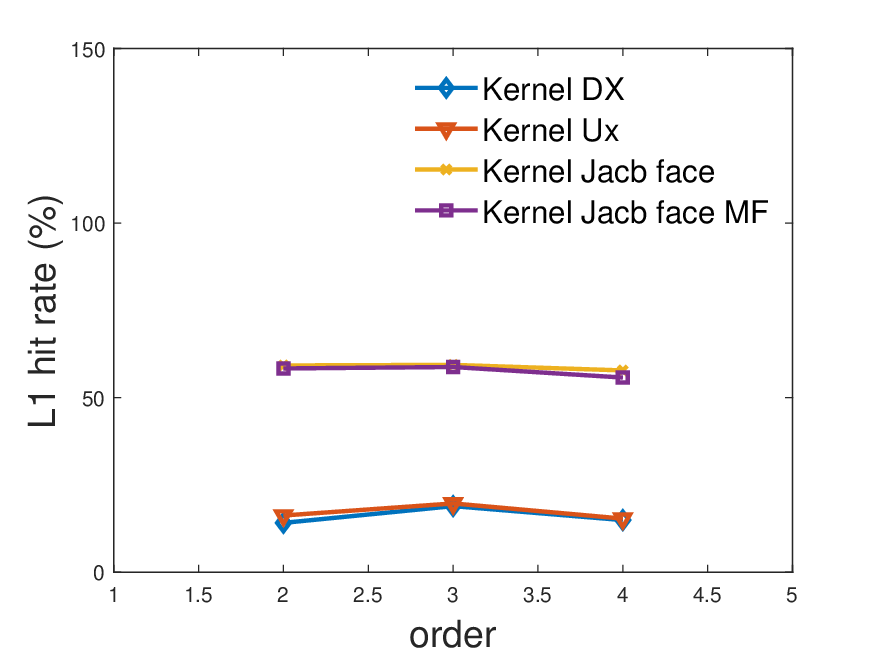}
		\caption{L1 hit rate}
		\label{fig:L1}
	\end{subfigure}
	\begin{subfigure}[t]{0.49\linewidth}
		\centering
		\includegraphics[width=1\textwidth]{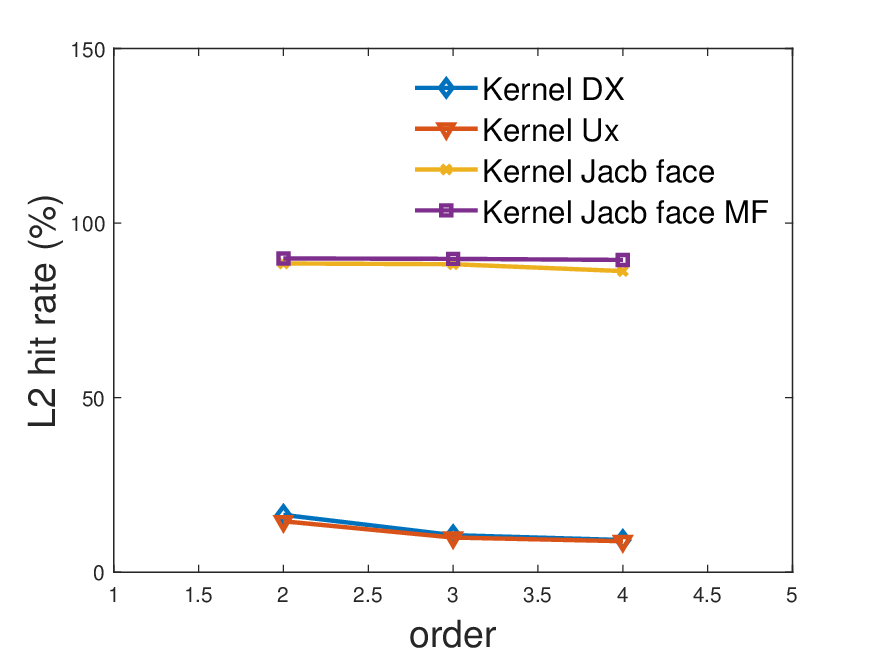}
		\caption{L2 hit rate}
		\label{fig:L2}
	\end{subfigure}
	\caption{\quad Figure (a) and (b) represent the DRAM bandwidth utilization and percentage of peak performance achieved for double-precision computational throughput , respectively; figure (c) and (d) illustrate the cache hit rates for L1 and L2 caches.}
	\label{fig:metrics}
\end{figure}

To build the roofline model, we first obtain the throughput and floating-point operation efficiency of the kernel functions. This information can be acquired by using the NVIDIA performance profiling tool, \textbf{Nsight Compute}.
Our primary focus centers on the floating-point performance and memory access characteristics of the kernels.
\cref{fig:metrics} illustrates the percentage of peak performance achieved for the key metrics for different orders.

The results in \cref{fig:metrics} indicate that kernels associated with matrix assembly exhibit higher cache hit rates, while those related to matrix-multiplication operations achieve higher memory bandwidth utilization.
As the order increases, the cache hit rates for all four kernel types show minimal variation, while the computational throughput of the matrix-multiplication related kernels demonstrates improvement.
The primary reason is that increasing the order has minimal impact on the compute-to-memory-access ratio of matrix-vector multiplication.
Larger matrices necessitate reading more data from memory, and each fetched element is used only once for a single multiplication and addition operation before being discarded, resulting in low cache hit rates.
The throughput, however, scales with order.
In contrast, matrix assembly kernels utilize shared memory to store the derivative matrix \cref{eq:jacb-matrix-4}, which is accessed repeatedly.
The size of this matrix remains constant regardless of the order, while the increase in order raises its read frequency.
This leads to sustained high cache hit rates, accompanied by a slight decrease in DRAM bandwidth utilization as the order increases.
The data and trends for assembling the full Jacobian matrix versus assembling only the block-diagonal entries are largely similar.
The primary distinction lies in floating-point performance: assembling only the block-diagonal components achieves higher floating-point efficiency. This improvement stems from the substantially reduced memory access volume for the block-diagonal matrix compared to the full Jacobian, particularly in three-dimensional simulations.

\begin{figure}[htp]
	\begin{subfigure}[t]{0.49\linewidth}
		\centering
		\includegraphics[width=1\textwidth]{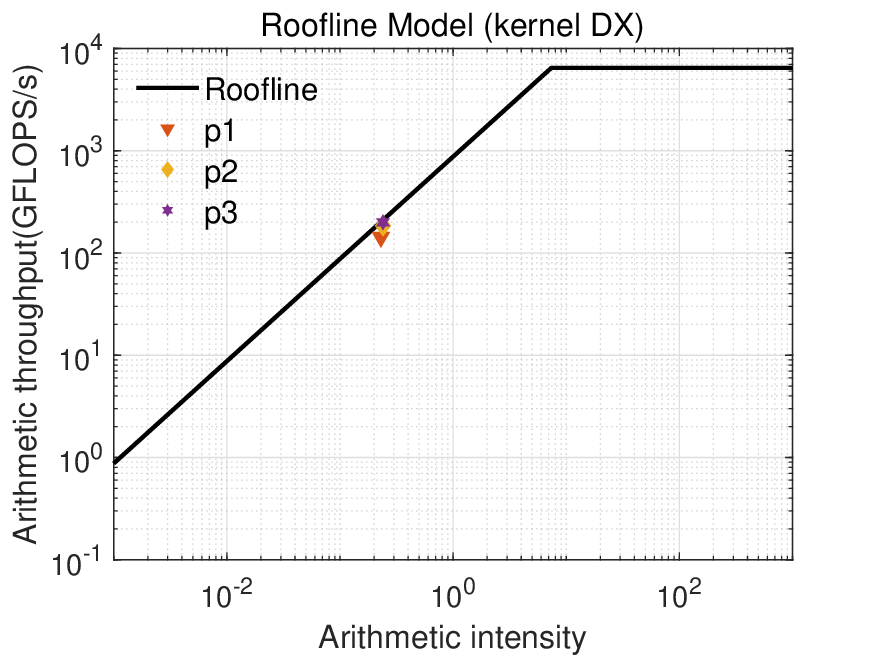}
		\caption{$Kernel\_Dx$}
		\label{fig:roofline-Dx}
	\end{subfigure}
	\begin{subfigure}[t]{0.49\linewidth}
		\centering
		\includegraphics[width=1\textwidth]{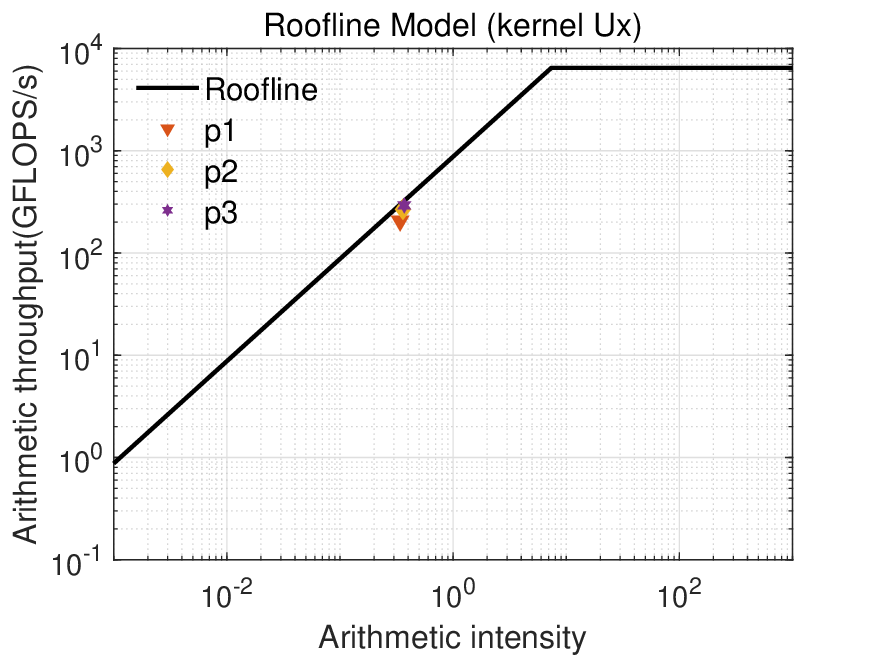}
		\caption{$Kernel\_Ux$}
		\label{fig:roofline-Ux}
	\end{subfigure}
	\begin{subfigure}[t]{0.49\linewidth}
		\centering
		\includegraphics[width=1\textwidth]{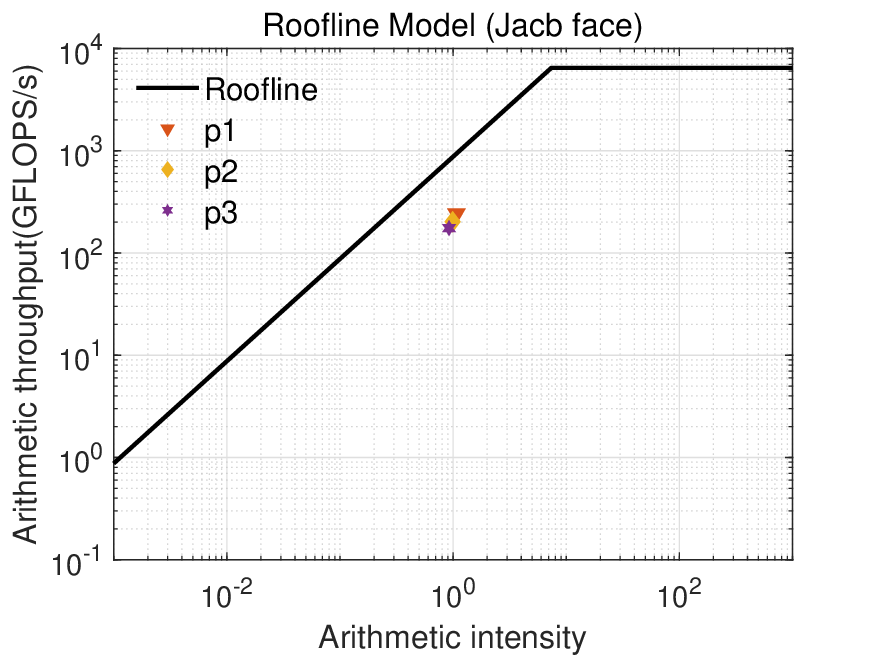}
		\caption{$Kernel\_Jacb\_face$}
		\label{fig:roofline-Jacb_face}
	\end{subfigure}
	\begin{subfigure}[t]{0.49\linewidth}
		\centering
		\includegraphics[width=1\textwidth]{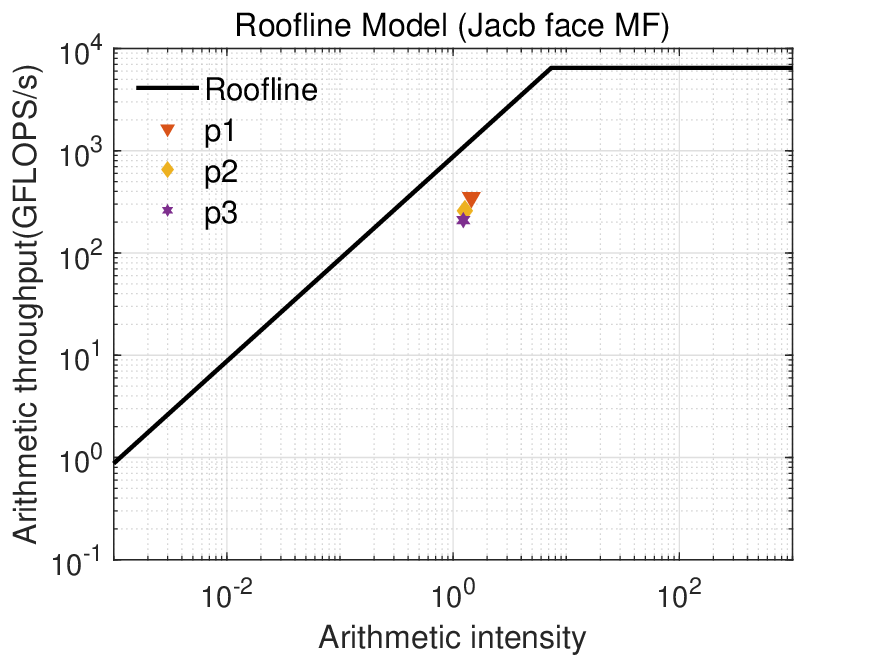}
		\caption{$Kernel\_Jacb\_face\_MF$}
		\label{fig:roofline-Jacb_face_MF}
	\end{subfigure}
	\caption{\quad The roofline model for kernel functions involved in sparse matrix operations and Jacobian matrix assembly (P1-P3)}
	\label{fig:roofline}
\end{figure}

With the data from \cref{fig:metrics}, we can directly calculate the arithmetic intensity and arithmetic throughput of the kernel functions.
\cref{fig:roofline} displays the results of the roofline analysis.
\cref{fig:roofline-Dx,fig:roofline-Ux} presents the roofline model for the sparse matrix-vector multiplication kernel function.
With increasing order, as the arithmetic intensity remains largely invariant, the performance of the kernel function approaches the roofline more closely.
\cref{fig:roofline-Jacb_face,fig:roofline-Jacb_face_MF} provides the roofline for the Jacobian matrix assembly kernel functions.
As previously analyzed, the Jacobian matrix assembly kernels, characterized by their high cache hit rates, are distance from the roofline.
This performance gap widens as the order increases.

\subsection{Strong parallel scalability}
We conducted a strong parallel scalability test, measuring the time taken for the residual to decrease to $10^{-12}$ across 1-8 GPUs. The test results are as follows:
\begin{table}[!htbp]
	\centering
	\setlength{\abovecaptionskip}{0pt}
	\setlength{\belowcaptionskip}{10pt}
	\caption{Results of strong parallel scalability test.}
	\label{tab:m6-scale}
	\begin{tabular}{lllllll}
		\hline
		\multicolumn{1}{l}{\multirow{1}{*}{ }} & \multicolumn{2}{l}{LSGS k=1} & \multicolumn{2}{l}{BRJ k=4} & \multicolumn{2}{l}{HSGS k=2}                                      \\
		\cline{2-7}
		GPUs                                   & Time(s)                      & Efficiency                  & Time(s)                      & Efficiency & Time(s)  & Efficiency \\
		\hline
		1                                      & $758.82$                     & $100\%$                     & $972.04$                     & $100\%$    & $662.73$ & $100\%$    \\
		2                                      & $383.07$                     & $99.04\%$                   & $481.79$                     & $100.8\%$  & $340.37$ & $97.35\%$  \\
		4                                      & $195.56$                     & $97.01\%$                   & $238.08$                     & $102\%$    & $178.32$ & $92.91\%$  \\
		8                                      & $107.42$                     & $88.30\%$                   & $133.02$                     & $91.3\%$   & $102.09$ & $81.14\%$  \\
		\hline
	\end{tabular}
\end{table}
The HSGS preconditioner incurs the highest computational and communication overhead, leading to the worst parallel scalability.
As the number of GPUs increases, LSGS discards more computations while also increasing the number of GMRES iterations.
However, even with 8 GPUs, it still achieves 88\% strong parallel scalability efficiency.
The computational workload and effectiveness of BRJ preconditioning exhibit minimal variation with the number of GPU cards, and it does not involve the construction of the Jacobian matrix among MPI units.
During the GMRES iteration process, the rounding errors of the computer may affect the number of iterations, leading to over 100\% strong parallel scalability at 2 and 4 GPUs.
Due to the decrease in the ratio between computation on one GPU and communication between different GPUs, the parallel scalability dropped to 91\% with eight GPUs.

\section{Verification and numerical test}
In this section, we will evaluate the numerical accuracy of the proposed algorithm and perform a comparative analysis with an alternative open-source implicit implementation.
The validation studies in this section encompass both steady and unsteady flow configurations.
Specifically, we will focus on evaluating the computational efficiency of explicit versus implicit schemes for simulating unsteady flows on GPU architectures.
For unsteady flow simulations, the inexact Newton method will be employed.
The Newton iteration process primarily consists of three components: construction of the Newton system, solution of the linearized equations, and update of the solution field.
The first component corresponds to the \textbf{LHS} and \textbf{RHS}, the second involves the \textbf{LS}, while the third constitutes a straightforward vector addition operation for solution update.
Each Newton iteration can be completed by invoking the previously implemented functions described in the preceding section.
For steady-state flow simulations, we utilize the GMRES method to solve \cref{eq:im-equation}, and the termination residual for the GMRES iterations is set to $10^{-3}$.

When employing implicit time methods, GMRES and BRJ preconditioning utilize matrix-free methods, while SGS and HSGS preconditioning use matrix-based methods.
When using BRJ preconditioning, there is no need to construct the $L$ and $U$ matrices.
If not specifically stated, grids are reordered based on greedy coloring when using SGS and HSGS preconditioning.
The GPU card used in the present work is the NVIDIA Tesla V100 GPU.
The CPU comparison codes are presented in serial versions, utilizing the Intel(R) Xeon(R) CPU E5-2698.

\subsection{Code Verification}
In this subsection, we will validate the accuracy of the GPU implementation by testing both steady and unsteady flow.

\subsubsection{Isentropic vortex}
The isentropic vortex case serves as an unsteady test primarily employed to validate the temporal accuracy of the implicit time discretization scheme and to evaluate its temporal resolution relative to the RK3 method.
The convergence tolerance for the Newton iterations is set to $10^{-8}$.
We conduct accuracy verification using three mesh resolutions: 1600, 6400, and 25600 elements.
The computational domain is defined as the square region $[-10,10] \times[-10,10]$ with simulations conducted over one complete period.
\cref{tab:BDF2-varying} sequentially present the accuracy tests for the BDF2 schemes.
\begin{table}[!htbp]
	\centering
	\setlength{\abovecaptionskip}{0pt}
	\setlength{\belowcaptionskip}{10pt}
	\caption{BDF2, varying CFL numbers}
	\label{tab:BDF2-varying}
	\begin{tabular}{lllllll}
		\hline
		\multicolumn{1}{l}{\multirow{1}{*}{ }} & \multicolumn{2}{l}{P1, CFL = 1} & \multicolumn{2}{l}{P2, CFL = 0.4} & \multicolumn{2}{l}{P3, CFL = 0.01}                                          \\
		\cline{2-7}
		Cell No.                               & error(rho)                      & order                             & error(rho)                        & order & error(rho)             & order \\
		\hline
		1600                                   & $4.618\times 10^{-04}$          &                                   & $4.199\times 10^{-04}$            &       & $2.617\times 10^{-05}$ &       \\
		6400                                   & $6.111\times 10^{-05}$          & 2.92                              & $4.175\times 10^{-05}$            & 3.33  & $1.555\times 10^{-06}$ & 4.06  \\
		25600                                  & $1.222\times 10^{-05}$          & 2.32                              & $5.249\times 10^{-06}$            & 2.99  & $9.526\times 10^{-08}$ & 3.99  \\
		\hline
	\end{tabular}
\end{table}
The tabulated results demonstrate that when spatial accuracy exceeds temporal accuracy, temporal refinement can preserve spatial convergence rates.
For instance, with third-order spatial discretization at CFL = 0.4, BDF2 achieves third-order temporal accuracy; 
similarly, with fourth-order spatial discretization at CFL = 0.01, BDF2 attains fourth-order accuracy.
Further enhancement of spatial accuracy necessitates progressively
smaller time steps or higher-order temporal discretization scheme \cite{pan_development_2022,xiaThirdorderImplicitDiscontinuous2015} to compensate for temporal accuracy limitations.

As will be illustrated in Sec. \ref{sec:cylinder}, the BDF schemes could be satisfactory in accuracy for some stiff problem simulations.

\subsubsection{3D Compressible Couette flow}
We tested three sets of grids with cell counts of 659, 5315, and 36272.
\cref{tab:couett-exact} shows the order test results with density residual converged to $10^{-13}$.
As anticipated, the errors introduced through temporal discretization simplifications do not affect the final solution accuracy once the flow field reaches convergence. The results verify the correctness of the spatial discretization.
\begin{table}[!htbp]
	\centering
	\setlength{\abovecaptionskip}{0pt}
	\setlength{\belowcaptionskip}{10pt}
	\caption{Compressible Couette flow order test}
	\label{tab:couett-exact}
	\begin{tabular}{lllllll}
		\hline
		\multicolumn{1}{l}{\multirow{1}{*}{ }} & \multicolumn{2}{l}{P1} & \multicolumn{2}{l}{P2} & \multicolumn{2}{l}{P3}                                          \\
		\cline{2-7}
		Cell No.                               & error(rho)             & order                  & error(rho)             & order & error(rho)             & order \\
		\hline
		659                                    & $1.599\times 10^{-04}$ &                        & $1.378\times 10^{-06}$ &       & $7.361\times 10^{-09}$ &       \\
		5315                                   & $2.419\times 10^{-05}$ & 2.72                   & $1.209\times 10^{-07}$ & 3.51  & $2.603\times 10^{-10}$ & 4.82  \\
		36272                                  & $4.321\times 10^{-06}$ & 2.48                   & $1.223\times 10^{-08}$ & 3.31  & $1.294\times 10^{-11}$ & 4.33  \\
		\hline
	\end{tabular}
\end{table}

\subsection{Efficiency comparison of explicit and implicit schemes}
In this subsection, we evaluate the overall efficiency of the code through two test cases, with particular emphasis on comparing the relative merits of explicit and implicit methodologies for unsteady flow simulations.
PyFR \cite{witherdenPyFROpenSource2014} is an open-source Python-based framework for solving advection-diffusion
type problems on streaming architectures using the Flux Reconstruction (FR) approach.
The PyFR is based on a nodal FR scheme with the viscous terms handled using local DG scheme.
The PyFR platform implements implicit time discretization through local pseudo-time-stepping combined with p-multigrid acceleration \cite{loppiLocallyAdaptivePseudotime2019}.
Under explicit time integration and at the same spatial accuracy, the performance comparison between our method and PyFR can be found in our previous work \cite{wangGPGPUbasedHeterogeneousParallel2025}.
In this subsection, we will compare our code with PyFR using unsteady flow test cases, including a comparison of their implicit implementations.

\subsubsection{Compressible Couette flow}
For steady-state flows where temporal accuracy is not a primary concern, implicit schemes demonstrate absolute superiority in computational efficiency.
This advantage remains evident even in GPU-accelerated implementations.

\begin{figure}[htp]
	\begin{subfigure}[t]{0.49\linewidth}
		\centering
		\includegraphics[width=1\textwidth]{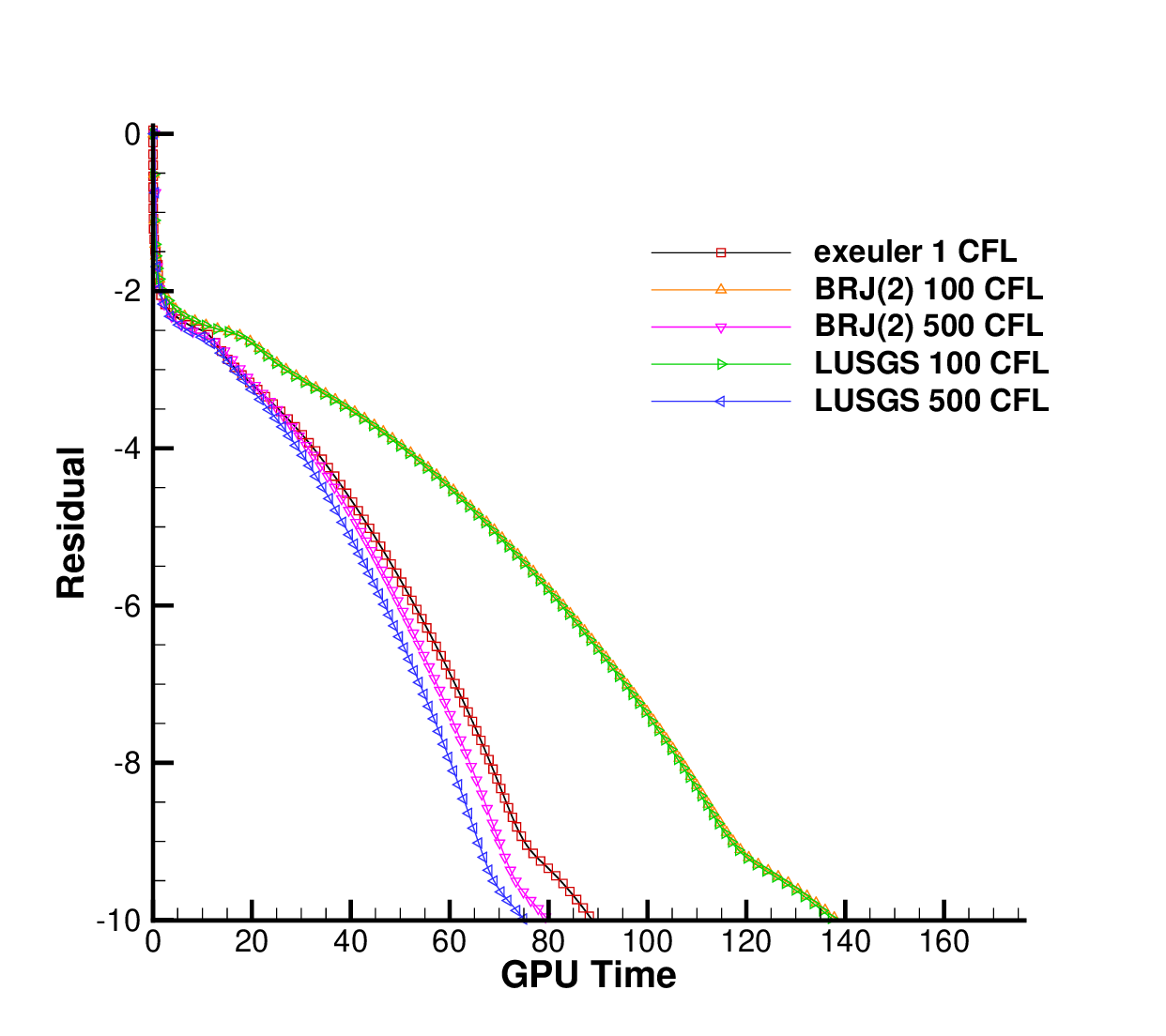}
		\caption{P1}
		\label{fig:coue-p1}
	\end{subfigure}
	\begin{subfigure}[t]{0.49\linewidth}
		\centering
		\includegraphics[width=1\textwidth]{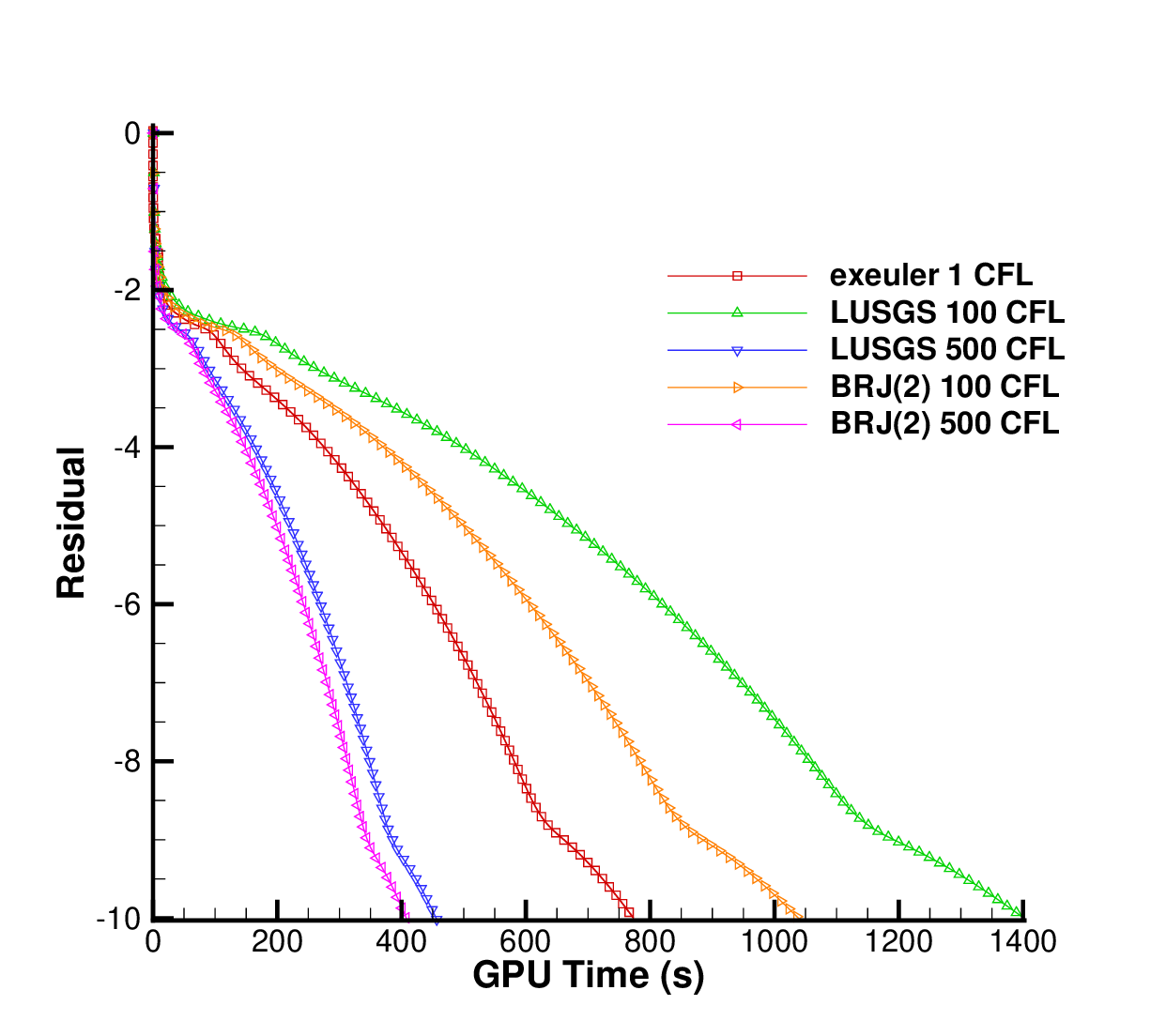}
		\caption{P2}
		\label{fig:coue-p2}
	\end{subfigure}
	\caption{\quad Convergence curve of the residual for the Couette flow. The horizontal axis represents GPU time, while the vertical axis represents the density residual. BRJ(2) denotes BRJ($k=2$).}
	\label{fig:coue}
\end{figure}

\cref{fig:coue} shows the residual convergence curves under different time discretization settings.
The results in the figure indicate that when the CFL number is set to 100 for the implicit method, the explicit time discretization shows faster convergence.
However, as the CFL number increases, the implicit method significantly outperforms the explicit method in convergence speed.

\subsubsection{Flow over a cylinder}\label{sec:cylinder}
We employ the two-dimensional flow over a cylinder as an unsteady flow test case, which is featured shedding of the Kármán vortex street.
The simulation is conducted at Reynolds number $Re=200$ and Mach number $M=0.2$, with a cylinder diameter $D=1$.
The initial flow field is initialized with freestream conditions, and the simulation is advanced from $t=0$ to $t=500$.

The computational mesh consists of 7,184 triangular elements and 7,875 quadrilateral elements.
The cylinder surface is discretized with 100 uniformly distributed points.

We will compare the computational time between PyFR and DDG (our implementation) while using the temporal evolution of lift and drag coefficients as metrics for accuracy assessment.
DDG employs RK3 for explicit time integration, while the implicit formulation utilizes BDF2 discretization solved with the identical nonlinear solution methodology applied in the isentropic vortex case, incorporating Block Relaxed Jacobi (BRJ(3)) preconditioning.
The term "BDF2-diag" denotes that the preconditioner employs an approximate Jacobian matrix wherein only the block-diagonal entries are assembled.
We directly adopt the configuration file of this test case provided in
the PyFR repository to run the PyFR simulation, which implements
implicit time discretization through local pseudo-time-stepping combined
with p-multigrid acceleration.
Third-order spatial discretization is adopted for the simulations and p-multigrid cycle was prescribed as 1-1-1-2-1-1-4 corresponding to polynomial orders 3-2-1-0-1-2-3.

\begin{figure}[htp]
	\begin{subfigure}[t]{0.49\linewidth}
		\centering
		\includegraphics[width=1\textwidth]{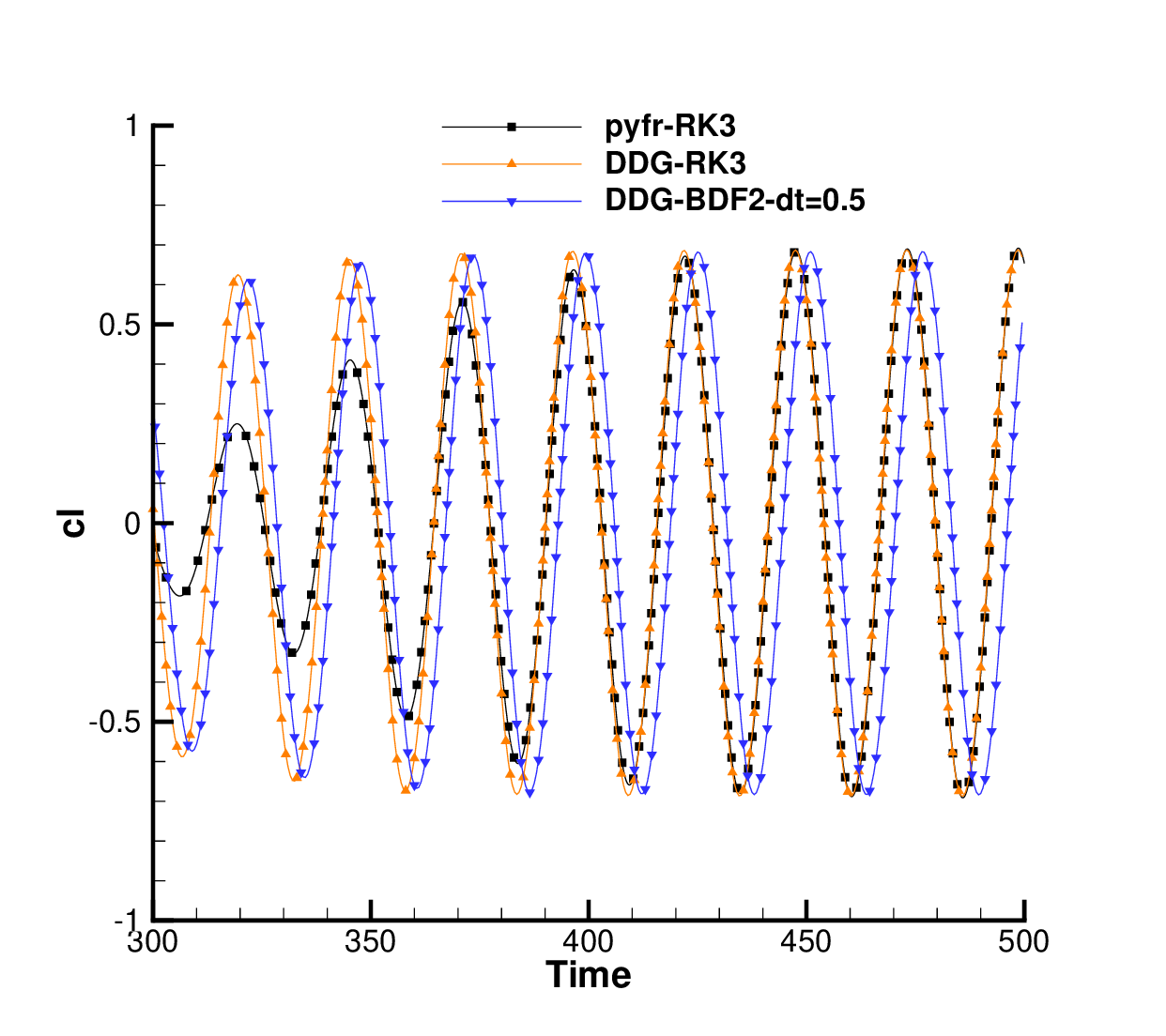}
		\caption{Cl}
		\label{fig:cylinder-cl}
	\end{subfigure}
	\begin{subfigure}[t]{0.49\linewidth}
		\centering
		\includegraphics[width=1\textwidth]{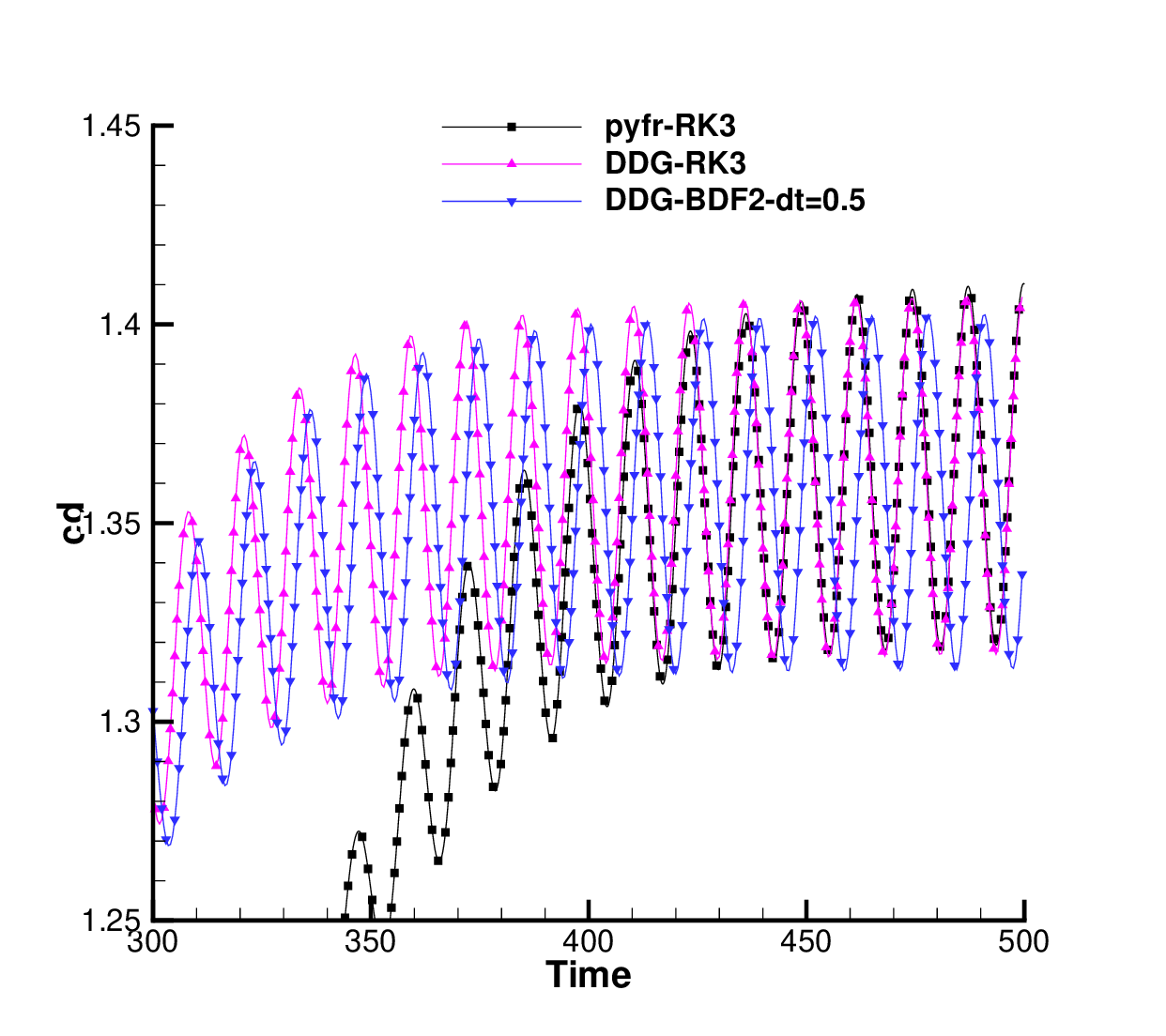}
		\caption{Cd}
		\label{fig:cylinder-cd}
	\end{subfigure}
	\caption{\quad Time history of lift and drag coefficients for DDG and PyFR.}
	\label{fig:clcd-cmp}
\end{figure}

\cref{fig:clcd-cmp} presents the time history of lift and drag coefficients for DDG and PyFR.
While the different numerical formulations cause a slight shift in the time required to reach the periodic state, the $C_l$ and $C_d$ histories align closely within the periodic regime.
\cref{tab:cylinder} presents the computational time on a single GPU for different temporal discretization schemes with varying time step sizes.
The time step for the explicit scheme represents the maximum stable value, preventing numerical instability.
For the pseudo-time-stepping method, the pseudo-dt indicates the maximum value ensuring convergence of inner iterations, with both pseudo-transient and inexact Newton methods achieving a convergence tolerance of $1\times 10^{-8}$ within each physical time step.
The pseudo-time step sizes in PyFR are set to 0.0001.
\begin{table}[!htbp]
	\centering
	\setlength{\abovecaptionskip}{0pt}
	\setlength{\belowcaptionskip}{10pt}
	\caption{Compare the efficiency with the PyFR code. Both Newton iteration and pseudo-time stepping iteration converge to $1\times 10^{-8}$. The pseudo-time step sizes in PyFR are set to 0.0001.}
	\label{tab:cylinder}
	\begin{tabular}{cccc}
		\hline
		Scheme & Code & Physical time step & GPU Time (s) \\
		\hline
		RK3    & PyFR & $0.00008$ & $8103 $  \\
		IRK3   & PyFR & $0.1    $ & $13549$  \\
		RK3    & DDG  & $0.0005 $ & $1188 $  \\
		BDF2   & DDG  & $0.5    $ & $388  $  \\
		BDF2   & DDG  & $0.1    $ & $917  $  \\
		\hline
	\end{tabular}
\end{table}

The results in \cref{tab:cylinder} indicate that, due to the time-step restriction imposed by inner iterations, PYFR's implicit computation is slower than its explicit counterpart. 
In contrast, the BDF2 scheme permits significantly larger time steps. When a time step of 0.5 (three orders of magnitude larger than that of explicit RK3) is employed, 
BDF2 requires only 32\% of the computational time needed by RK3 to complete the simulation.
Moreover, once the flow reaches a periodic solution, the computational time per time step using the BDF2 scheme becomes nearly constant. 
For a time step size of 0.5 , each step requires approximately 120 GMRES iterations, with about 5 restarts in total and around 6 Newton iterations.

\begin{figure}[htp]
	\begin{subfigure}[t]{0.49\linewidth}
		\centering
		\includegraphics[width=1\textwidth]{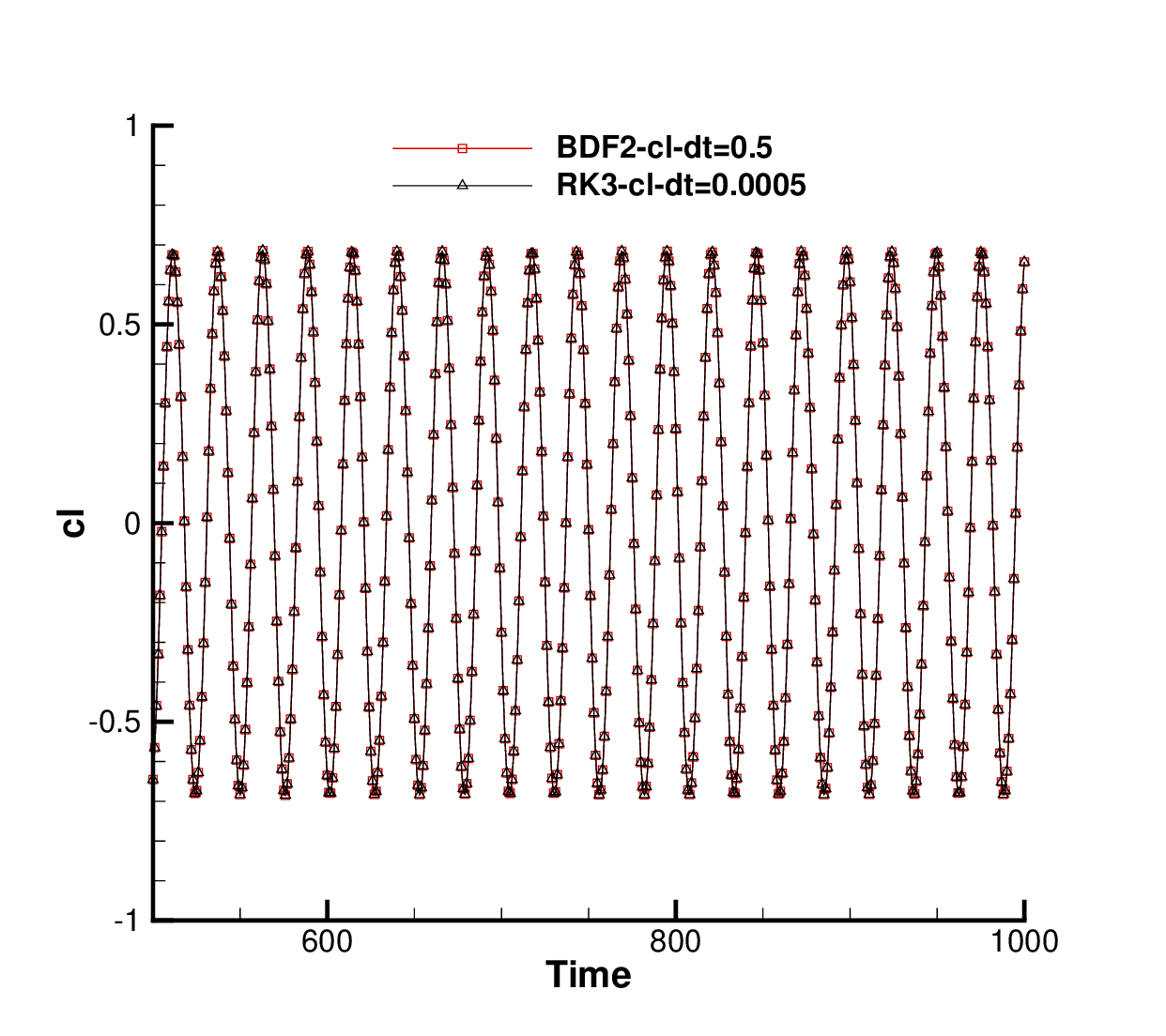}
		\caption{Cl}
		\label{fig:cylinder-cl1}
	\end{subfigure}
	\begin{subfigure}[t]{0.49\linewidth}
		\centering
		\includegraphics[width=1\textwidth]{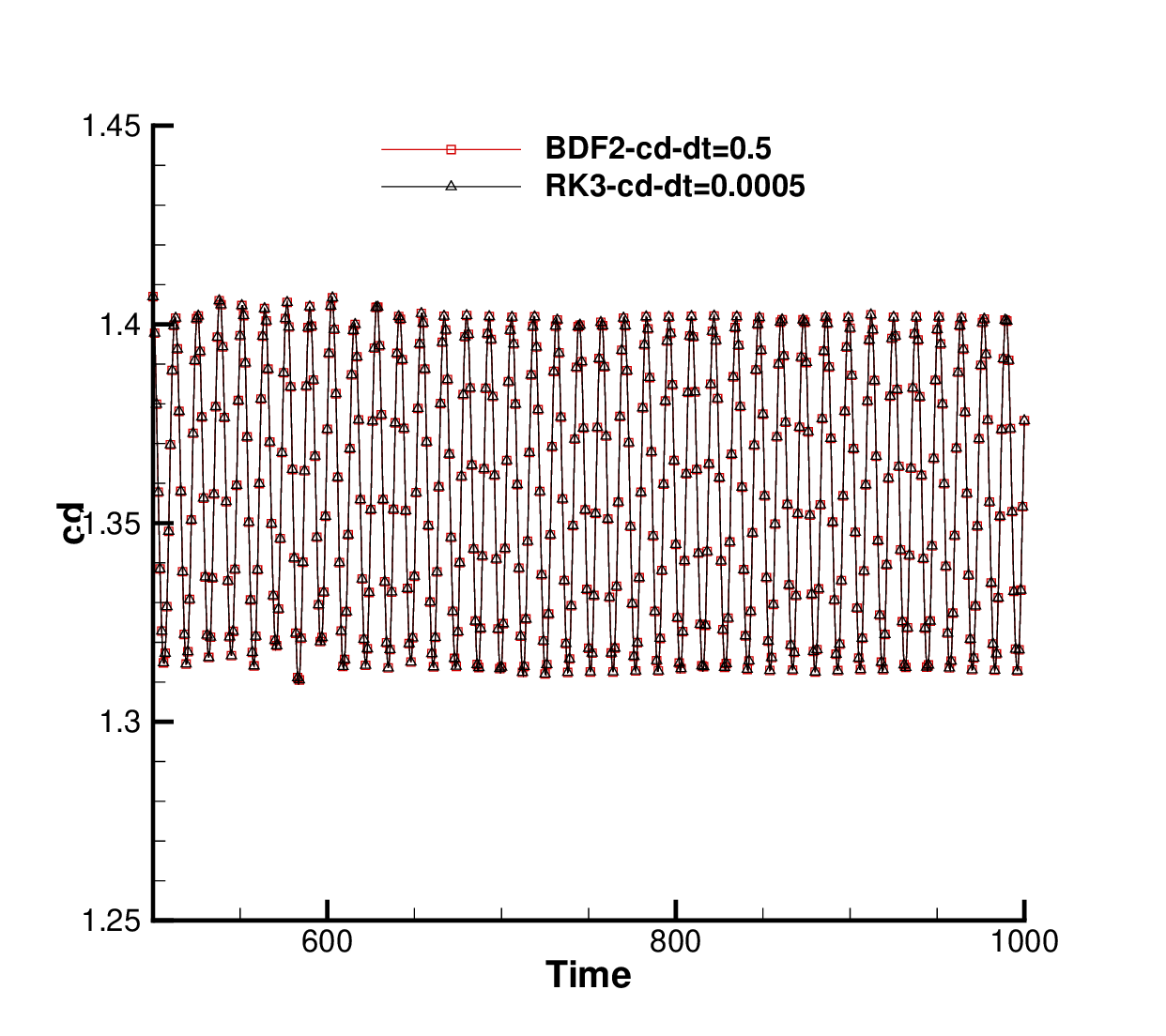}
		\caption{Cd}
		\label{fig:cylinder-cd1}
	\end{subfigure}
	\caption{\quad Time history of lift and drag coefficients, restarted from the same flow field at t=500.}
	\label{fig:clcd-continue}
\end{figure}
Using the flow field generated by RK3 as the baseline, we conducted continuation simulations with both RK3 and BDF2 schemes, maintaining a BDF2 time step of 0.5.
The results presented in \cref{fig:clcd-continue} demonstrate that the temporal evolution of lift and drag coefficients obtained from both methods is essentially congruent.
These results indicate that the BDF2 scheme retains the capability to resolve temporal disturbances even when utilizing substantially larger time steps.

\section{Conclusions}
We presented the GPU parallelization and GPU/MPI hybrid parallel framework of the 3D implicit DDG algorithm on unstructured grids.
For steady-state flows, we employ the BDF1 scheme and solve only the linearized systems.
For unsteady flow simulations, we utilize both BDF1 and BDF2 formulations, coupled with an inexact Newton method for nonlinear system resolution.

Two preconditioning methods, BRJ and SGS, were employed and analyzed.
The matrix-free implementation of SGS proves computationally inefficient; therefore, we selectively neglect off-diagonal jacobi entries only when employing the BRJ preconditioner.
During the matrix assembly phase, computing only the block-diagonal entries reduces computational time by over 40\%.
Since the BRJ preconditioner constructs only the block-diagonal Jacobian matrix, it offers an advantage over the SGS preconditioner for unsteady flow simulations.

Both excessive and insufficient GMRES iterations can result in slower convergence rates for the GMRES solver.
This sensitivity is particularly pronounced on GPU architectures, underscoring the critical importance of efficient preconditioning, especially when solving unsteady flow problems.
The iteration count per preconditioning application directly impacts the efficiency of the preconditioner, representing a critical balance between preconditioning overhead and GMRES iteration reduction.
Restarting becomes necessary when the GMRES iteration dimension becomes excessive, with the inner iteration dimension preferably maintained below 50.
When computing steady-state flows, the optimal preconditioning parameters are not static, as they must accommodate the substantial variation in time step sizes between initial and advanced solution stages.
Numerical results indicate that the preconditioner with adaptive parameter selection outperforms the one with fixed parameters.

We utilized the roofline model to analyze kernel functions related to linear system solvers and jacobian matrices, providing performance close to the roofline.
In the tests of parallel scalability, the strong scaling efficiency is 90\% from 1 to 8 GPU cards.
Numerical experiments demonstrate that implicit methods maintain absolute superiority for steady-state flow simulations on GPU architectures.
For unsteady flow simulations, the BDF2 scheme achieves comparable results to RK3 with significantly reduced computational time, while employing time steps three orders of magnitude larger than those used in RK3.

\noindent {\bf Acknowledgments}
This research was supported by the Foundation of State Key Laboratory of Aerodynamics, the National Numerical Wind-tunnel Project, and the National Natural Science Foundation of China (No. 12571580).

\bibliographystyle{unsrt}
\bibliography{reference}

\end{document}